\documentclass[11pt,a4paper]{article}
\usepackage[margin=26mm]{geometry}
\usepackage{amsmath,amssymb,amsthm,booktabs,array,mathtools}
\usepackage{placeins}
\usepackage[hidelinks]{hyperref}
\newtheorem{theorem}{Theorem}[section]
\newtheorem{lemma}[theorem]{Lemma}
\newtheorem{corollary}[theorem]{Corollary}
\theoremstyle{remark}
\newtheorem{remark}[theorem]{Remark}
\newcommand{\F}{\mathbb F}
\newcommand{\wt}{\operatorname{wt}}
\newcommand{\ord}{\operatorname{ord}}
\newcommand{\rad}{\operatorname{rad}}
\newcommand{\Tr}{\operatorname{Tr}}
\newcommand{\ceil}[1]{\left\lceil #1\right\rceil}
\newcommand{\fl}[1]{\left\lfloor #1\right\rfloor}
\newtheorem{example}[theorem]{Example}
\title{Length Bounds and Constructions of Repeated-Root Constacyclic MDS Symbol-Pair Codes}
\author{Lin Zhao}
\date{}
\begin{document}
\maketitle
\begin{abstract}
Determining the maximum possible length of a code with a prescribed minimum distance is a fundamental problem in coding theory. We investigate repeated-root constacyclic MDS symbol-pair codes over $\F_q$, where $q=p^m$ and $p$ is odd, with dimension at least three and minimum symbol-pair distance at least five. We show that the code length is of the form $p\ell$, with $\gcd(p,\ell)=1$, except for a code of length nine in characteristic three. We establish distance-dependent upper bounds on the code length by treating $p=3$ and $p\ge5$ separately. We also construct infinite families of MDS symbol-pair codes with minimum symbol-pair distance at least eight. Several families attain the corresponding upper bounds and have longer lengths or larger distances than the indicated existing constructions. Concrete examples further show that some of the remaining bounds are tight.
\end{abstract}
\par
\medskip
\begingroup
\footnotesize
\noindent Lin Zhao is with the Hubei Key Laboratory of Applied Mathematics, Faculty of
Mathematics and Statistics, Hubei University, Wuhan 430062, China
(E-mail: \href{mailto:linnzhaoo@163.com}{linnzhaoo@163.com}).\par
\endgroup

\section{Introduction}
As high-density data storage technologies advance, the spatial resolution of a reading device may be insufficient to distinguish adjacent symbols, so that the outputs of a read operation are overlapping pairs of symbols rather than individual symbols. To protect against errors in such channels, Cassuto and Blaum~\cite{Cassuto} introduced symbol-pair codes and investigated the relationship between the symbol-pair distance and the Hamming distance, code constructions and decoding, and bounds on code sizes. A symbol-pair code with minimum symbol-pair distance $d_p$ can correct up to
\[
\left\lfloor\frac{d_p-1}{2}\right\rfloor
\]
symbol-pair errors. Thus, the minimum symbol-pair distance is an important parameter determining the error-correcting capability of a symbol-pair code.

Since the introduction of symbol-pair codes, considerable progress has been made in several directions. Cassuto and Litsyn~\cite{CassutoLitsyn} investigated algebraic constructions and asymptotic bounds for symbol-pair codes. Elishco, Gabrys and Yaakobi~\cite{ElishcoGabrysYaakobi} further studied bounds and constructions for codes over symbol-pair read channels. In terms of decoding, Takita et al.~\cite{Takita} proposed a syndrome decoding algorithm for symbol-pair codes. Ma and Luo~\cite{MaLuoWeight} investigated the symbol-pair weight distributions of MDS codes and simplex codes over finite fields. Moreover, Yaakobi, Bruck and Siegel~\cite{YaakobiBS} extended the symbol-pair read channel model to $b$-symbol read channels and studied corresponding code constructions and decoding algorithms.

Chee et al.~\cite{Chee} established a Singleton-type bound for symbol-pair codes. For a linear code of length $n$ and dimension $k$ with minimum symbol-pair distance $d_p$, we have
\[
d_p\leq n-k+2.
\]
A code attaining this bound is called a maximum distance separable (MDS) symbol-pair code. For convenience, we denote an MDS symbol-pair code over $\F_q$ of length $n$ and minimum symbol-pair distance $d_p$ by an $(n,d_p)_q$ MDS symbol-pair code. Owing to the optimality of their parameters, the construction and study of MDS symbol-pair codes have attracted considerable attention.

Several approaches to constructing MDS symbol-pair codes have been developed. Chee et al.~\cite{Chee} constructed several classes of MDS symbol-pair codes by using classical MDS codes, interleaving techniques and Eulerian graphs. Ding et al.~\cite{DingGeZhang} constructed MDS symbol-pair codes with various lengths and minimum symbol-pair distances by using projective geometry and elliptic curves. In particular, they proved that, for a prime power $q$, a linear $(n,5)_q$ MDS symbol-pair code exists if and only if
\[
5\leq n\leq q^2+q+1.
\]
More recently, Zheng, Wang and Zhu~\cite{ZhengWangZhu} employed matrix-product codes to construct several classes of MDS symbol-pair codes with good parameters.

Constacyclic codes have a rich algebraic structure and are an important tool for constructing MDS symbol-pair codes. Kai, Zhu and Li~\cite{KaiZhuLi} constructed MDS symbol-pair codes with minimum symbol-pair distance five or six by using constacyclic codes, yielding lengths up to $q^2+q+1$. Li and Ge~\cite{LiGe} subsequently extended the results in~\cite{KaiZhuLi}. Recently, Qiu and Fang~\cite{QiuFang} constructed three classes of MDS symbol-pair codes with minimum symbol-pair distances seven, eight and nine, respectively, by using simple-root cyclic codes.

Among constructions based on constacyclic codes, those using repeated-root constacyclic codes have received particular attention. Chen, Lin and Liu~\cite{ChenLinLiu} constructed several classes of MDS symbol-pair codes from repeated-root codes. Kai et al.~\cite{KaiEtAl} further constructed MDS symbol-pair codes of lengths $p(p+1)$ and $2p(p-1)$. Dinh et al.~\cite{DinhPrime,Dinh2p} determined the symbol-pair distances of repeated-root constacyclic codes of lengths $p^s$ and $2p^s$ and characterized the MDS symbol-pair codes within these families. Ma and Luo~\cite{MaLuo,MaLuo78} constructed MDS symbol-pair codes with several relatively large minimum symbol-pair distances, including ten and twelve. Li~\cite{Li5p}, Tang and Luo~\cite{TangLuo}, and Zheng and Wang~\cite{ZhengWang} also investigated repeated-root MDS symbol-pair codes of various lengths. Some representative constructions in the literature are summarized in Table~\ref{tab:known_mds_pair}, where $p$ is an odd prime.

\begin{table}[htbp]
\centering
\caption{Some known MDS symbol-pair codes from repeated-root constacyclic codes.}
\label{tab:known_mds_pair}
\renewcommand{\arraystretch}{1.15}
\begin{tabular}{@{}clc@{}}
\toprule
$(n,d_p)_q$ & Conditions & References \\
\midrule
$(\ell p,5)_p$ & $p\geq5,\ \ell>2,\ \ell\mid(p-1)$ & \cite{ChenLinLiu} \\
$(\ell p,6)_p$ & $\ell>2,\ \ell\mid(p-1)$ & \cite{TangLuo} \\
$(3p,6)_p$ & $p\geq5$ & \cite{ChenLinLiu} \\
$(p^2+p,6)_p$ & $p\geq3$ & \cite{KaiEtAl} \\
$(2p^2-2p,6)_p$ & $p\geq3$ & \cite{KaiEtAl} \\
$(3p,7)_p$ & $p\geq5$ & \cite{ChenLinLiu} \\
$(4p,7)_p$ & $p\equiv3\pmod{4}$ & \cite{KaiEtAl} \\
$(4p,7)_p$ & $p\equiv1\pmod{4}$ & \cite{MaLuo78} \\
$(5p,7)_p$ & $p\equiv1\pmod{5},\ p\neq41$ & \cite{MaLuo78} \\
$(3p,8)_p$ & $p\equiv1\pmod{3}$ & \cite{ChenLinLiu} \\
$(5p,8)_p$ & $p\equiv1\pmod{5}$ & \cite{MaLuo78} \\
$(3p,10)_p$ & $p\equiv1\pmod{3}$ & \cite{MaLuo} \\
$(3p,12)_p$ & $p\equiv1\pmod{3}$ & \cite{MaLuo} \\
\bottomrule
\end{tabular}
\end{table}

As illustrated in Table~\ref{tab:known_mds_pair}, much effort has been devoted to constructing repeated-root constacyclic MDS symbol-pair codes with long code lengths and large minimum symbol-pair distances. However, a construction with specific parameters establishes the existence of a code with those parameters, but does not rule out the existence of a longer code with the same minimum symbol-pair distance. To further explore the possibility of obtaining repeated-root constacyclic MDS symbol-pair codes with better parameters, we consider the following question: \emph{For a given finite field and a prescribed minimum symbol-pair distance, how long can a repeated-root constacyclic MDS symbol-pair code be?}

In this paper, we investigate this problem over $\F_q$, where $q=p^m$ and $p$ is odd. We consider repeated-root constacyclic MDS symbol-pair codes of dimension at least three and minimum symbol-pair distance at least five. We first derive restrictions on the possible code lengths, and then establish length bounds for each prescribed distance. Since the possible distances and lengths differ in characteristics three and at least five, we treat them separately. Furthermore, we construct several infinite families with minimum symbol-pair distance at least eight. In particular, we obtain codes of length $p(q-1)$ and minimum symbol-pair distance eight for $p\ge5$ and $m\ge2$, attaining the length bound. In characteristic three, we also give families of distances eight, nine, ten and twelve attaining the corresponding length bounds in the stated field ranges. We compare their parameters with related existing constructions. For the other upper bounds, we give individual attaining examples when available, without claiming equality in cases where attainment has not been established.

The remainder of this paper is organized as follows. Section~\ref{sec:prelim} introduces notation and preliminary results. Section~\ref{sec:general} establishes structural restrictions and general length bounds. Sections~\ref{sec:charthree} and~\ref{sec:pge5} determine length bounds in the cases $p=3$ and $p\ge5$, respectively, and give attaining examples. Section~\ref{sec:constructions} presents theoretical infinite families with minimum symbol-pair distance at least eight and compares their parameters with existing constructions. Section~\ref{sec:conclusion} concludes the paper.

\section{Preliminaries}\label{sec:prelim}
Throughout the paper, unless stated otherwise, we consider repeated-root constacyclic codes of dimension $k\geq3$ and minimum symbol-pair distance $d_p\geq5$ over $\F_q$. A generator or check polynomial specified without a multiplier is understood to have multiplier $1$. Scalar normalization, introduced below, is used to obtain root-multiplicity restrictions.
For a vector $c=(c_0,\ldots,c_{n-1})\in\F_q^n$, all coordinate subscripts are read modulo $n$. Its symbol-pair weight is
\[
\wt_p(c)=|\{i:(c_i,c_{i+1})\ne(0,0)\}|.
\]
The minimum nonzero pair weight is denoted by $d_p$. A linear code of dimension $k$ is MDS in the symbol-pair metric if $d_p=n-k+2$. Put $r=n-k$. For a nonzero codeword with proper support, its pair weight equals its Hamming weight plus the number of cyclic runs of nonzero coordinates. In particular, $\wt_p(c)\le2\wt_H(c)$.

Write $n=P\ell$, where $P=p^s$, $s\ge1$ and $\gcd(p,\ell)=1$. For the calculations with multiplier one, let
\[
x^\ell-1=\prod_i f_i(x),\qquad
g(x)=\prod_i f_i(x)^{e_i},\qquad
h(x)=\frac{x^n-1}{g(x)}=\prod_i f_i(x)^{b_i},
\]
For an element $\alpha$ algebraic over $\F_q$, let $M_\alpha(x)$ denote its monic minimal polynomial over $\F_q$. The $f_i$ are distinct monic irreducible polynomials, $0\le e_i\le P$ and $b_i=P-e_i$. Thus $r=\deg g$ and $k=\deg h$. Whenever roots are counted below, they are counted over a splitting field (equivalently, an irreducible factor is counted with its degree).

\begin{lemma}\label{lem:period}
After normalization to multiplier one, the following properties hold for every MDS symbol-pair code under consideration.
\begin{enumerate}
\item The projective order of the cyclic shift on the code is $n$: no nonidentity shift modulo $n$ acts as a scalar.
\item If $g$ divides $x^u-\lambda$ for some $u>0$ and $\lambda\in\F_q^*$, then $n\mid u$. In particular, the order of $x$ modulo $g$ is $n$.
\end{enumerate}
\end{lemma}
\begin{proof}
A nonzero codeword can be chosen with $k-1$ consecutive zero coordinates, since these coordinates impose at most $k-1$ homogeneous linear conditions. Its set of zero adjacent pairs consists of exactly $k-2$ consecutive positions, because the MDS property permits at most $k-2$ zero pairs. This nonempty proper interval cannot be invariant under a nonidentity cyclic translation. This proves the first assertion. For the second, reduce $u$ modulo $n$ using $x^n=1\pmod g$. If the remainder is nonzero, $x^u-\lambda$ modulo $x^n-1$ is a weight-two codeword, of pair weight at most four. This contradicts $d_p\ge5$.
\end{proof}

\begin{lemma}\label{lem:periodic}
For $P=p^s$, we have
\begin{equation}\label{eq:periodic}
\sum_i\deg(f_i)\bigl(p\min(b_i,P/p)-b_i\bigr)\le2p-2.
\end{equation}
If $\sum_i\deg(f_i)\fl{b_i/p}>0$, then
\begin{equation}\label{eq:frob}
r\le2\sum_i\deg(f_i)\ceil{e_i/p}.
\end{equation}
If at least one root of $x^\ell-1$ is not a root of $g$, then
\begin{equation}\label{eq:fullfrob}
r\le2\deg\rad(g).
\end{equation}
\end{lemma}
\begin{proof}
The subcode of words of period dividing $n/p$ is obtained by multiplying a length-$n/p$ cyclic code by $(x^n-1)/(x^{n/p}-1)$. The dimension of the shorter code is
\[
K_0=\sum_i\deg(f_i)\min(b_i,P/p).
\]
If $K_0>0$, its pair-distance is at most $n/p-K_0+2$. Repetition multiplies the pair weight by $p$, so $r+2\le n-pK_0+2p$. This yields~\eqref{eq:periodic}; when $K_0=0$ the inequality is immediate.

Consider the length-$n/p$ cyclic code generated by $\prod_i f_i^{\ceil{e_i/p}}$. Its dimension is
\[
K_1=\sum_i\deg(f_i)\fl{b_i/p}.
\]
If $K_1>0$, its Hamming distance is at most $1+\sum_i\deg(f_i)\ceil{e_i/p}$. The $p$th power of a nonzero polynomial in this shorter code belongs to $C$, and its nonzero positions are separated by at least one zero coordinate. Its pair weight equals twice its Hamming weight. This proves~\eqref{eq:frob}. The same argument using $P$th powers of the simple-root code generated by $\rad(g)$ gives~\eqref{eq:fullfrob}.
\end{proof}

\begin{lemma}\label{lem:product}
Suppose $P=p$. For $1\le a\le p$, let $D_a$ be the number of roots of $h$ of multiplicity at least $a$. If $D_a\ge1$ and $a\ge2$, then
\begin{equation}\label{eq:one}
k\ge(a-2)\ell+2.
\end{equation}
If $D_a\ge2$ and $a\ge2$, then
\begin{equation}\label{eq:two}
k\ge(a-2)\ell+(p-a+2)D_a-2(p-a).
\end{equation}
Equivalently, for $t=p-a$ and $D_a\ge2$,
\begin{equation}\label{eq:t}
r\le(t+2)(\ell-D_a+2)-4.
\end{equation}
\end{lemma}
\begin{proof}
Use the Chinese remainder theorem to label a coordinate $i$ by $i\bmod\ell$ and $i\bmod p$. Over a splitting field, the sequences belonging to $C$ are spanned by $\beta^{-i}P(i\bmod p)$, where $\beta$ is a root of $h$ and $P$ has degree less than its multiplicity. This follows from the annihilating polynomial of the shift: the $b$ sequences $\beta^{-i}i^j$, $0\le j<b\le p$, span the generalized eigenspace of dimension $b$. The same description, or scalar descent, shows that
\[
c_i=v_{i\bmod\ell}P(i\bmod p)
\]
belongs to $C$ whenever $v$ lies in the length-$\ell$ simple-root cyclic code whose check roots have multiplicity at least $a$ in $h$, and $\deg P<a$. This shorter code is defined over $\F_q$ and has dimension $D_a$.

Choose a nonzero polynomial $P$ with $a-1$ consecutive roots in $\F_p$. Then $a-2$ residue classes modulo $p$ consist of starts of zero adjacent pairs, regardless of $v$. Taking $v\ne0$ gives at least $(a-2)\ell$ zero pairs, proving~\eqref{eq:one}.

If $D_a\ge2$, choose a nonzero $v$ with $D_a-1$ consecutive zero coordinates. In addition to the $(a-2)\ell$ pair starts already counted, there are $p-a+2$ further starts for each of the $D_a-2$ internal adjacent positions of this zero block, and at least one further start at each boundary. Consequently,
\[
k-2\ge(a-2)\ell+(p-a+2)(D_a-2)+2.
\]
This proves~\eqref{eq:two} and~\eqref{eq:t}.
\end{proof}

\subsection{Repetition exponent}
\begin{theorem}\label{thm:exp}
For every odd prime $p$, a repeated-root cyclic MDS symbol-pair code with $k\ge3$ and $d_p\ge5$ has length $p\ell$, $\gcd(p,\ell)=1$, with the only possible exception
\[
p=3,\qquad [n,k,d_p]_q=[9,5,6]_q.
\]
The exceptional parameters are attained by $g(x)=(x-1)^4$.
\end{theorem}
\begin{proof}
Suppose $s\ge2$. If all $b_i<p$, then~\eqref{eq:periodic} gives $(p-1)k\le2p-2$, impossible. Hence~\eqref{eq:frob} applies. Every root with exponent not divisible by $p$ contributes at least one to the left side of~\eqref{eq:periodic}. Since $\ceil{e/p}\le e/p+(p-1)/p$ for such exponents, we obtain
\begin{equation}\label{eq:rlarge}
r\le \frac{4(p-1)^2}{p-2}.
\end{equation}

For $p\ge5$, $p^2-2>4(p-1)^2/(p-2)$. By~\eqref{eq:periodic}, an exponent $e>P-P/p$ must have $b=P-e\le2$, including the possibility $b=0$. Such an exponent would be at least $P-2$, contradicting~\eqref{eq:rlarge}. Thus every exponent contributes $e$ to~\eqref{eq:periodic}, and $r\le2p-2$.

If $P\ge p^3$, then $g\mid x^{n/p}-1$, which gives a codeword of pair weight at most four. If $P=p^2$, for the same reason some exponent $E$ must exceed $p$. It is unique and belongs to a linear factor, because $r\le2p-2$. By~\eqref{eq:frob},
\[
r\le2(2+r-E).
\]
Thus $r=2p-2$, $E=p+1$, and all the other $p-3$ roots of $g$ have multiplicity one. If any root of $x^\ell-1$ is omitted from $g$, then~\eqref{eq:fullfrob} gives $r\le2(p-2)$, impossible. Otherwise $\ell=p-2$ and $g=(x-\beta)^p(x^\ell-1)$. The polynomial $[(x^\ell-1)(x-\beta)]^p$ is a nonzero codeword of pair weight at most eight, less than $r+2=2p$. This excludes $s\ge2$ for $p\ge5$.

Let $p=3$. Equation~\eqref{eq:rlarge} gives $r\le16$. If $P\ge27$, the preceding argument gives $r\le4$ and $g\mid x^{n/3}-1$, again impossible. It remains to consider $P=9$. The contributions of an individual root of exponent $e$ to~\eqref{eq:periodic}, and to the inequality $r-2\sum_i\deg(f_i)\ceil{e_i/3}\le0$, respectively, are
\[
\begin{array}{c|rrrrrrrrrr}
e&0&1&2&3&4&5&6&7&8&9\\ \hline
\text{first}&0&1&2&3&4&5&6&4&2&0\\
\text{second}&0&-1&0&1&0&1&2&1&2&3
\end{array}
\]
The first sum is at most four. If $e=9$ occurs, there is one such root and either three or four roots of exponent one, with no other positive exponents. Equation~\eqref{eq:fullfrob} excludes any omitted root. Hence $\ell=4$ or $5$ and $g=(x-\beta)^8(x^\ell-1)$. The nonzero word $[(x^\ell-1)(x-\beta)^2]^3$ has pair weight at most twelve, less than $r+2$. If $e=8$ occurs without $e=9$, there must be exactly one such root and two roots of exponent one. Here $r=10$ and $\deg\rad(g)=3$. An omitted root contradicts~\eqref{eq:fullfrob}, whereas no omitted root gives $\ell=3$, contrary to $\gcd(3,\ell)=1$. Exponents seven are impossible by the two sums in the table. Consequently $r\le4$. Some exponent must exceed three, or else $g\mid x^{n/3}-1$. It follows that $g=(x-\beta)^4$, and Lemma~\ref{lem:period} gives $n\mid9$ and hence $n=9$.

For $g=(x-1)^4$ in length~$9$, a parity-check column at $i=a+3b$, $a,b\in\{0,1,2\}$, is equivalent to $(1,a,\binom a2,b)^T$. These columns are pairwise nonproportional. Any three columns including two adjacent positions are independent: the first three components distinguish the three values of $a$, and the fourth distinguishes positions with the same $a$. Four consecutive columns are independent since the generator degree is four. No nonzero codeword can therefore have pair weight at most five, and the Singleton bound gives $d_p=6$.
\end{proof}

\subsection{Multiplicity inequalities}
Let $A_j$ denote the number of roots of $x^\ell-1$ of multiplicity $j$ in $g$, where $0\le j\le p$. In particular,
\[
r=\sum_{j=1}^p jA_j,\qquad
k=\sum_{j=0}^{p-1}(p-j)A_j.
\]
Lemma~\ref{lem:periodic} yields
\begin{equation}\label{eq:cost}
\sum_{j=1}^{p-1}jA_j\le2p-2.
\end{equation}
When $A_0>0$, it also gives
\begin{equation}\label{eq:A}
\sum_{j=3}^p(j-2)A_j\le A_1.
\end{equation}
Using~\eqref{eq:t} with $t=1$ (when $A_0+A_1\ge2$) gives
\begin{equation}\label{eq:B}
A_1+\sum_{j=4}^p(j-3)A_j\le A_2+2.
\end{equation}
We will refer to a multiplicity list such as $(3,2,1)$ as the list of positive generator-root multiplicities, including each conjugate root separately.

\subsection{Constacyclic normalization}
A $\lambda$-constacyclic code, for $\lambda\in\F_q^*$, is an ideal of
$\F_q[x]/(x^n-\lambda)$. Write $n=P\ell$, $P=p^s$, $\gcd(p,\ell)=1$, and let $\mu\in\F_q^*$ be the unique element with $\mu^P=\lambda$. Thus
\[
x^n-\lambda=(x^\ell-\mu)^P.
\]
We distinguish the condition $\lambda\in(\F_q^*)^n$ from $\lambda\notin(\F_q^*)^n$, where $(\F_q^*)^n=\{a^n:a\in\F_q^*\}$. The former case admits normalization to a cyclic code over the ground field. The latter condition is not meant as a claim about equivalence under arbitrary coordinate permutations.

\begin{lemma}\label{lem:extension}
Scalar extension preserves the dimension, symbol-pair distance and MDS property of a linear code. If $\beta^n=\lambda$ in a finite extension, the coordinate scaling
\[
(c_0,c_1,\ldots,c_{n-1})\longmapsto
(c_0,\beta c_1,\ldots,\beta^{n-1}c_{n-1})
\]
takes the extended $\lambda$-constacyclic code to a cyclic code, preserving pair weights and all root multiplicities. When $\beta\in\F_q^*$ this is an equivalence over the ground field.
\end{lemma}
\begin{proof}
A set of coordinates supports a nonzero codeword precisely when the corresponding columns of a full-rank parity-check matrix are linearly dependent. Each column rank is unchanged on extending scalars. Since the pair weight of a support $S$ is $|S\cup(S-1)|$, the minimum pair-distance is unchanged. The substitution $x\mapsto\beta x$ identifies the two polynomial quotient rings because $(\beta x)^n-\lambda=\lambda(x^n-1)$. It preserves zeros in every coordinate and scales all generator and check roots by $\beta^{-1}$ without changing their multiplicities.
\end{proof}

Consequently, all root-multiplicity restrictions below apply to constacyclic codes with roots counted in $x^\ell-\mu$. The exceptional $[9,5,6]_q$ case has only one generator root, which is rational because the generator polynomial is over $\F_q$. Its ninth power is $\lambda$, so it is already normalizable over $\F_q$. Length bounds in terms of $q$ cannot, in general, be transferred by scalar extension alone.

We will also use a projective-order observation directly over the ground field. If $T$ is the $\lambda$-constacyclic shift, then $T^n=\lambda I$. For $k\ge3$, choosing a word with $k-1$ consecutive zeros shows, as in Lemma~\ref{lem:period}, that $T^u$ cannot act as a scalar on the code for $0<u<n$. Equivalently, such a scalar relation is impossible modulo the check polynomial $h$. Likewise, if $g\mid x^u-a$ for $a\in\F_q^*$ and $0<u<n$, there is a nonzero word of pair weight at most four. More generally, if $g\mid x^u-a$ with $u>0$, reduce $u$ modulo $n$ using $x^n=\lambda$ to see that $n\mid u$.

For length $n=p\ell$ and a root $a$ of order $\ell$, a coordinate $i$ is uniquely specified by $(t,z)=(i\bmod p,a^i)$, where $t\in\F_p$ and $z\in\langle a\rangle$. Adjacent positions correspond to $(t,z)$ and $(t+1,az)$. A word supported in a cyclic interval of at most $r=\deg g$ positions is zero, since a cyclic shift reduces it to a polynomial of degree less than $r$ divisible by $g$.

For a fixed field $\F_q$ and a prescribed minimum symbol-pair distance $d$, let $N(q,d)$ denote the maximum length of a repeated-root constacyclic MDS symbol-pair code of dimension at least three, where the maximum is taken over all multipliers in $\F_q^*$. A dash in a table denotes nonexistence.

The minimum symbol-pair distances of the explicit codes in the examples of Sections~\ref{sec:charthree} and~\ref{sec:pge5} were checked by computer using exact arithmetic over finite fields.

\section{Structural restrictions and general length bounds}\label{sec:general}
\subsection{Root multiplicities in characteristic three}
\begin{theorem}\label{thm:three}
For $p=3$ and $k\ge6$,
\[
d_p\in\{5,6,7,8,9,10,12\}.
\]
More generally, either $k\le5$ or $d_p\le12$.
\end{theorem}
\begin{proof}
Theorem~\ref{thm:exp} permits us to take $n=3\ell$. We have $A_1+2A_2\le4$ and $A_1\le A_2+2$; the latter follows from~\eqref{eq:B} if $A_0+A_1\ge2$, and is immediate otherwise. Thus $A_1\le2$. If $A_0=0$, then $k=2A_1+A_2\le5$. If $A_0>0$, equation~\eqref{eq:A} gives $A_3\le A_1$. For $k\ge6$ and $r\ge3$ the possible triples are
\[
\begin{array}{c|l}
r &(A_1,A_2,A_3)\\ \hline
3&(1,1,0)\\
4&(1,0,1),\ (2,1,0),\ (0,2,0)\\
5&(2,0,1)\\
6&(1,1,1)\\
7&(2,1,1)\\
8&(2,0,2)\\
10&(2,1,2).
\end{array}
\]
The result follows from $d_p=r+2$.
\end{proof}

\subsection{Root multiplicities in characteristics at least five}
\begin{lemma}\label{lem:miss}
Let $p\ge5$ and $A_0>0$. Then $A_p=0$ and the list of positive generator-root multiplicities is one of
\[
\begin{array}{c|l}
r & \text{multiplicity list}\\ \hline
3 &(2,1)\\
4 &(3,1),\ (2,2),\ (2,1,1)\\
5 &(3,1,1)\\
6 &(3,2,1)\\
8 &(4,2,1,1).
\end{array}
\]
\end{lemma}
\begin{proof}
If $A_p>0$, then~\eqref{eq:A} gives $A_1\ge p-2$, in particular $A_0+A_1\ge2$. By~\eqref{eq:B}, $A_2\ge(2p-5)A_p-2\ge2p-7$. This contradicts~\eqref{eq:cost}, because $A_1+2A_2\ge5p-16>2p-2$. Thus $A_p=0$.

Let $E$ be the largest positive multiplicity and let $D=\deg\rad(g)$. Since $(x^\ell-1)^E$ is a nonzero codeword of pair weight at most $2(E+1)$,
\[
r\le2E,\qquad r\le2D.
\]
The second inequality follows from~\eqref{eq:A}. If $E\le2$, the first inequality yields the stated lists of degree at most four. If $E\ge3$, it is unique: otherwise $r\le2E$ forces exactly two roots and contradicts $r\le2D$. For the other roots the sum of their multiplicities minus one is $r-E-(D-1)\le1$. Thus these roots are simple, except possibly one double root. At least one simple root is present by~\eqref{eq:A}. Applying~\eqref{eq:B} shows that $r\le5$ if there is no double root and $r\le8$ otherwise. Enumerating these possibilities under $r\le2D$ and $r\le2E$ gives exactly the displayed necessary lists.
\end{proof}

\begin{lemma}\label{lem:fullnofull}
Let $p\ge5$, $A_0=A_p=0$ and $\ell\ge3$. If $\ell=3$, then
\[
r\in\{4,5,6,7,8,10\}.
\]
If $\ell\ge4$, then $r\le8$. Moreover, $\ell\ge4$ and $r=8$ imply $\ell=4$ and multiplicities $(4,2,1,1)$.
\end{lemma}
\begin{proof}
Arrange the multiplicities in nonincreasing order $E\ge t\ge u\ge\cdots\ge1$. As in Lemma~\ref{lem:miss}, $r\le2E$, so all the other multiplicities sum to at most $r/2$. By~\eqref{eq:t} with threshold $t$, $r\le3t+2$. If $\ell\ge4$, using threshold $u$ also gives $r\le4u+4$. These inequalities hold when the threshold is at most $p-2$; if it is $p-1$, the corresponding displayed inequality holds directly from $r\le2E\le2p-2$. Thus
\[
\frac r2\ge t+u+1\ge\frac{r-2}{3}+\frac{r-4}{4}+1,
\]
so $r\le8$. Equality forces $t=2,u=1,\ell=4,E=4$.

If $\ell=3$, inequality~\eqref{eq:one} gives $r\le3u+4$ (again immediate if $u=p-1$). Then
\[
\frac r2\ge t+u\ge\ceil{(r-2)/3}+\ceil{(r-4)/3}.
\]
This implies $r\le12$ and excludes $r=9,11,12$. Also $r=3$ would give all multiplicities one, contrary to $r\le2E$. This establishes the result.
\end{proof}

\begin{lemma}\label{lem:full}
For $p\ge5$, if $A_0=0$, $A_p>0$ and $k\ge6$, then $\ell\le2$.
\end{lemma}
\begin{proof}
Write $b_1\ge\cdots\ge b_D>0$ for the positive check-root multiplicities, and put $A=\ell-D=A_p\ge1$. Here $b_j\le p-1$ and
\begin{equation}\label{eq:kinterval}
p(D-2)+2\le k=\sum_{j=1}^D b_j\le(p-1)D
\end{equation}
by~\eqref{eq:cost}. If $D=1$, the shift on $C$ is scalar after $p$ steps, so $\ell=1$ by Lemma~\ref{lem:period}. If $D=2$ and $\ell\ge3$, Lemma~\ref{lem:product} gives $b_1\le2+(k-2)/\ell$ and $b_2\le2+(k-4)/\ell$. Therefore $k(\ell-2)\le4\ell-6$. As $k\ge6$, this forces $\ell=3,k=6$; rounding the two bounds gives $b_1\le3,b_2\le2$, a contradiction.

Suppose $D\ge3$. Let $S=\sum_{j=1}^{p-1}jA_j$. If $A_1\ge2$, inequality~\eqref{eq:B} implies $A_1\le A_2$ since $A_p\ge1$ and $p\ge5$. Therefore $S\ge3D/2$. If $A_1\le1$, then $S\ge2D-1$. In either case
\begin{equation}\label{eq:D}
D\le(4p-4)/3.
\end{equation}

For each $j\ge2$, at least $j$ check roots have multiplicity at least $b_j$. Using~\eqref{eq:two} with $a=b_j$ when $b_j\ge2$, we get
\[
b_j\le 2+\frac{k-p(j-2)-4}{\ell-j+2}.
\]
If the numerator is negative, $b_j\le1$. Similarly, $b_1\le2+(k-2)/\ell$. When the numerator is nonnegative, replace $\ell$ by $D+1$ in the upper bound. Summing gives the necessary inequality
\begin{align*}
k\le U(k)&=2D+\frac{k-2}{D+1}+\frac{k-4}{D+1}\\
&\quad+\sum_{j=3}^D\max\left\{0,\frac{k-p(j-2)-4}{D-j+3}\right\}.
\end{align*}
The function $U(k)-k$ is convex on the interval~\eqref{eq:kinterval}. Put $k_0=p(D-2)+2$, $k_1=(p-1)D$ and
\[
L_D=\frac{2}{D+1}+\sum_{j=3}^D\frac1j.
\]
Direct substitution gives
\[
\begin{aligned}
U(k_0)-k_0&=2D+2p-\tfrac43-(3p+2)L_D+\tfrac2{D+1},\\
U(k_1)-k_1&=3D-(p+D+4)L_D+\tfrac2{D+1}.
\end{aligned}
\]
For $D\ge12$, $L_D\ge7/4$ and $p\ge(3D+4)/4$ by~\eqref{eq:D}, so both expressions are negative. For $6\le D\le11$, substitution of $p=\ceil{(3D+4)/4}$ gives negativity, which persists as $p$ increases. For $3\le D\le5$ and $p\ge7$, both expressions are negative except $D=3,p=7,k=k_0$, where the first is zero. At this endpoint the negative numerator for $j=D$ implies $b_D\le1$, so $U(k_0)$ overestimates the sum by at least one. For $p=5$ and $3\le D\le5$, taking integer parts of the individual bounds (and $b_D\le1$ when its numerator is negative) gives the following maxima of $\sum_j b_j-k$ permitted by the bounds:
\[
\begin{array}{c|ccc}
D&3&4&5\\ \hline
k\text{ range}&7\text{--}12&12\text{--}16&17\text{--}20\\
\text{maximum}&-1&-1&-2
\end{array}
\]
Every case contradicts $k=\sum_j b_j$. This excludes $D\ge3$ and completes the proof.
\end{proof}

\subsection{Low-dimensional codes and the length-\texorpdfstring{$2p$}{2p} case}
\begin{lemma}\label{thm:low}
Suppose $\lambda\in(\F_q^*)^n$ and $k=3,4$ or $5$. Except for the length-nine case of Theorem~\ref{thm:exp}, put $n=p\ell$. The following restrictions hold:
\[
\begin{array}{c|l}
k&\text{condition on }\ell\\\hline
3&\ell\mid q-1\\
4&\ell\mid q-1\text{ or }\ell\text{ is an odd divisor of }q+1\\
5,\ p\ge5&\ell=1,2\text{ or }(\ell=3\text{ and }3\mid q-1)\\
5,\ p=3&\ell\mid q-1\text{ or }\ell\text{ is an odd divisor of }q+1.
\end{array}
\]
Here $p\ell\ge k+3$. The split-root check-polynomial constructions used for the converse in later length characterizations are given in the proof.
\end{lemma}
\begin{proof}
By Lemma~\ref{lem:extension}, normalize the multiplier to one. By Theorem~\ref{thm:exp} only length $p\ell$ and the exceptional parameters need be considered. If $\ell>k-2$, inequality~\eqref{eq:one} shows that every check-root multiplicity is at most two. The number $D$ of distinct check roots satisfies $pD-k\le2p-2$ by~\eqref{eq:periodic}. For $k=3,4$, if $\ell\le k-2$ the bound is immediate, and otherwise $D\le2$. In dimension three, the two roots have multiplicities two and one, so both are rational and $\ell\mid q-1$ by Lemma~\ref{lem:period}. In dimension four the two roots are both double. If they are rational the same argument applies. Otherwise, the check polynomial is the square of an irreducible quadratic with root $\alpha$. The projective shift period is at most $p\ord(\alpha\F_q^*)$ in $\F_{q^2}^*/\F_q^*$, so $\ell=\ord(\alpha\F_q^*)$ by Lemma~\ref{lem:period}. Furthermore $\ord(\alpha)\mid\ell$, and hence $\langle\alpha\rangle\cap\F_q^*=\{1\}$ and $\ell$ divides the odd part of $q+1$. In particular $\ell\le(q+1)/2\le q-1$.

If $k=5$ and $p\ge5$, then $D\le2$. For $\ell>3$, all multiplicities would be at most two, contradicting $k=5$. If $\ell=3$, the maximum multiplicity is three by~\eqref{eq:one}; thus $D=2$ and the two multiplicities are three and two. The two roots must be rational, so $3\mid q-1$. This proves the restriction when $p\ge5$.

If $k=5$ and $p=3$, then $\ell>3$ implies $D=3$ with multiplicities two, two and one. If all roots are rational then $\ell\mid q-1$. The only other possibility is a simple rational root together with the square of an irreducible quadratic. After scaling by a geometric sequence, the codewords can be written
\[
c_i=a+\Tr_{q^2/q}((b+ci)\alpha^i)
\]
with $a\in\F_q$ and $b,c\in\F_{q^2}$, where $i$ in the coefficient is reduced modulo three. By projective shift order, $\ord(\alpha)=\ell$. Choose $a=b=0$ and $c\ne0$ with $\Tr_{q^2/q}(c)=0$. The number of zero pairs at the two boundaries of the identically zero residue class modulo three is at least $2|\langle\alpha\rangle\cap\F_q^*|$. As this is at most $k-2=3$, the intersection is trivial. Hence $\ell$ divides the odd part of $q+1$. If $\ell\le3$, then $\ell\le2$ since $p=3$. These restrictions also imply nonexistence in dimension four for $q=3$.

For later use, we record the split-root check-polynomial constructions. Let $\gamma$ be primitive in $\F_q$. In dimensions three and four use $(x-1)^2(x-\gamma)$ and $(x-1)^2(x-\gamma)^2$, respectively, in length $p(q-1)$ (the dimension-four construction is used only for $q>3$). Write $z=\gamma^{-i}$, $t=i\bmod p$ and $\rho=\gamma^{-1}$. Codewords have the form
\[
c_i=P(t)+Q(t)z,
\]
where $\deg P\le1$ and $\deg Q\le0$ or $1$, respectively. The zero-pair conditions imply
\[
P(t+1)Q(t)-\rho P(t)Q(t+1)=0.
\]
For nonzero $P,Q$ this is a nonzero polynomial (its leading coefficient has the factor $1-\rho$) of degree at most $k-2$. For a fixed $t$, at most one $z$ yields a zero pair, since two consecutive rows cannot both be identically zero. If either polynomial is zero, no zero pair occurs. This gives the MDS property.

For $p\ge5,k=5$, take $\gamma$ of order $\ell=3$ if $3\mid q-1$ and of order $\ell=2$ otherwise, with $h=(x-1)^3(x-\gamma)^2$. Here $\deg P\le2,\deg Q\le1$. The same elimination bounds the number of zero pairs by three when both polynomials are nonzero. If $Q=0$, the polynomial $P$ can have at most one pair of consecutive roots, giving at most $\ell\le3$ zero pairs. The case $P=0$ is immediate.

For $p=3$ and $q\ge9$, take $h=(x-1)^2(x-\gamma)^2(x-\gamma^2)$ in length $3(q-1)$. Codewords have the form
\[
c_i=f_t(z)=P(t)+Q(t)z+az^2,
\qquad \deg P,\deg Q\le1.
\]
If $a=0$, the same two-linear-polynomial argument gives the desired bound. If $a\ne0$, consider the three equations $f_t(z)=f_{t+1}(\rho z)=0$, one for each $t\in\F_3$. Each has at most one common root unless the two quadratic polynomials are proportional. If no equation has two roots in $\F_q^*$, there are at most three zero pairs. Otherwise, translate $t$ so the equation for $t=0$ has two distinct nonzero roots. Write $f_0(z)=B+Cz+az^2$. Then
\[
f_1(\rho z)=\rho^2 f_0(z),\qquad
f_2(z)=-(1+\rho^2)B-(1+\rho)Cz+az^2.
\]
For a root $x$ of $f_0$, direct substitution gives
\begin{align*}
f_2(\rho^2 x)&=-(\rho-1)^2\big((\rho+1)^2B+\rho^2 Cx\big),\\
f_2(\rho^{-1}x)&=-\rho^{-2}(\rho-1)^2\big((\rho+1)^2B+Cx\big).
\end{align*}
Here $B\ne0$ and $\rho\ne\pm1$. If $C=0$, neither of the other two equations has a root. If $C\ne0$, each has at most one root. If both had a root, the two roots of $f_0$ would be $x$ and $\rho^2x$, with $x=-(\rho+1)^2B/(\rho^2C)$. Vieta's formula would imply $1+\rho^2=(\rho+1)^2$, a contradiction. (If $1+\rho^2=0$, Vieta's formula instead gives $C=0$.) Thus the total number of zero pairs is at most three, and the code is MDS. For $q=3$, the length-six dimension-three construction is also covered.
\end{proof}

\begin{lemma}\label{lem:twofamily}
For every odd $p$ and every integer $k$ with $3\le k\le2p-3$, the length-$2p$ code with check polynomial
\[
h(x)=(x-1)^{\ceil{k/2}}(x+1)^{\fl{k/2}}
\]
is an MDS symbol-pair code of parameters $[2p,k,2p-k+2]_q$.
\end{lemma}
\begin{proof}
Write $a=\ceil{k/2}$, $b=\fl{k/2}$, so $0\le a-b\le1$. All codewords have the form $P(t)+(-1)^iQ(t)$, where $t=i\bmod p$, $\deg P<a$ and $\deg Q<b$. If both polynomials are nonzero, a zero pair implies
\[
P(t+1)Q(t)+P(t)Q(t+1)=0.
\]
The polynomial on the left is nonzero (its leading coefficient is twice the product of the leading coefficients), with degree at most $k-2$. At most one of the signs yields a zero pair unless $P(t)=Q(t)=P(t+1)=Q(t+1)=0$, in which case the root has multiplicity at least two. Hence the number of zero pairs is at most $k-2$. When one of $P,Q$ is zero, its nonzero counterpart has at most $a-1$ roots, and the number of consecutive root pairs in $\F_p$ is at most $a-2$ (or zero if it has no roots); the number of zero pairs is at most $2(a-2)\le k-2$. The result follows.
\end{proof}

\subsection{A simple-root MDS condition}
\begin{lemma}\label{lem:ordinary}
If $A_0>0$ and $r\ne4$ in the multiplicity lists of Lemma~\ref{lem:miss} or Theorem~\ref{thm:three}, then the length-$\ell$ simple-root cyclic code generated by $\rad(g)$ is a Hamming MDS code, of redundancy $D=\ceil{r/2}\le5$.
\end{lemma}
\begin{proof}
In every indicated case $D=\deg\rad(g)=\ceil{r/2}$. Taking $p$th powers of nonzero words in the shorter code yields $d_H\ge\ceil{(r+2)/2}=D+1$, which is its Hamming Singleton bound.
\end{proof}

\subsection{Constacyclic multipliers without an \texorpdfstring{$n$}{n}th root: necessary conditions}
Throughout this subsection assume $\lambda\notin(\F_q^*)^n$. In particular neither $g$ nor $h$ has a rational root: any such root $\beta\in\F_q^*$ would satisfy $\beta^n=\lambda$. Hence a group of roots of any fixed positive multiplicity cannot have size one.

\begin{lemma}\label{lem:types}
Let $C$ be a nontrivial repeated-root constacyclic MDS symbol-pair code with $\lambda\notin(\F_q^*)^n$. Then $n=p\ell$ and $\ell\ge2$. If $\ell=2$, then $x^2-\mu$ is irreducible and $g=(x^2-\mu)^e$, where $2\le e\le p-2$. If $\ell\ge3$, one of the following holds:
\begin{enumerate}
\item $k=4$ and $h=f^2$ for an irreducible quadratic $f$;
\item $r=4$ and $g=f^2$ for an irreducible quadratic $f$;
\item $p=3$, $k\ge6$, $r=8$, and $g=f^3F$ for distinct irreducible quadratics $f,F$.
\end{enumerate}
\end{lemma}
\begin{proof}
The preceding normalization excludes $s\ge2$ since the only exceptional case has a rational root. If $\ell=1$, the sole root of $x-\mu$ is rational, impossible. If $\ell=2$, $x^2-\mu$ has no rational root and is irreducible. Both $k=2(p-e)$ and $r=2e$ are at least three, giving the stated range.

Let $\ell\ge3$. If $3\le k\le5$, the number $D$ of distinct check roots satisfies $pD-k\le2p-2$. For $k=3,4$ this gives $D\le2$. As there are no rational roots, $h$ must be a power of an irreducible quadratic; thus $k=4$ and $h=f^2$. For $k=5$, we have $D\le2$ if $p\ge5$ and $D\le3$ if $p=3$. Without rational roots these degree bounds allow only a single irreducible factor of degree two or three, making degree five impossible.

Suppose $k\ge6,p\ge5$. If $A_0>0$, Lemma~\ref{lem:miss} shows that only the multiplicity list $(2,2)$ has no multiplicity occurring just once. It gives $g=f^2$. If $A_0=0,A_p>0$, Lemma~\ref{lem:full} contradicts $\ell\ge3$. If $A_0=A_p=0$, the largest multiplicity $E$ is attained by at least two roots. Since $\ell\ge3$, $r>2E$, contrary to the codeword bound $r\le2E$ used in Lemma~\ref{lem:fullnofull}. Finally, for $k\ge6,p=3$, the lists of Theorem~\ref{thm:three} show that the only possible triples having no component equal to one are $(0,2,0)$ and $(2,0,2)$, giving (ii) and (iii), respectively.
\end{proof}

\begin{lemma}\label{lem:quotient}
Suppose $n=p\ell$ and let $\alpha$ be a root of an irreducible quadratic factor of $x^\ell-\mu$. Put
\[
J=\ord(\alpha\F_q^*)\quad\text{in }\F_{q^2}^*/\F_q^*.
\]
If $h=M_\alpha^2$ or $g=M_\alpha^2$, then $J=\ell$. If $p=3$ and $g=M_\alpha^3M_\delta$ for a distinct irreducible quadratic $M_\delta$, then again $J=\ell$.
\end{lemma}
\begin{proof}
Since $\alpha^\ell=\mu$, we have $J\mid\ell$. The polynomial $x^{pJ}-\alpha^{pJ}=(x^J-\alpha^J)^p$ belongs to $\F_q[x]$ and is divisible by $M_\alpha^p$. If $h=M_\alpha^2$ or $g=M_\alpha^2$, the projective-order observation following Lemma~\ref{lem:extension} implies $pJ\ge n$, so $J=\ell$.

In the remaining case suppose $J<\ell$. Then the polynomial
\[
(x^{3J}-\alpha^{3J})M_\delta(x)
\]
is divisible by $g$ and has degree $3J+2<n$. Its support is contained in two intervals of length three, so its pair weight is at most eight. This contradicts $d_p=10$. Thus $J=\ell$ in every case.
\end{proof}

\begin{corollary}\label{cor:necessarydiv}
If $\lambda\notin(\F_q^*)^n$ and a nontrivial repeated-root MDS symbol-pair code exists, then
\[
n=p\ell,\qquad \ell\text{ is an even divisor of }q+1,\qquad
\lambda\text{ is a nonsquare in }\F_q^*.
\]
\end{corollary}
\begin{proof}
By Lemmas~\ref{lem:types} and~\ref{lem:quotient}, $\ell\mid q+1$ (also true when $\ell=2$). If $\ell$ is odd, $\gcd(p\ell,q-1)=1$ and every $\lambda$ is a $p\ell$th power, a contradiction. If $\ell$ is even, $\gcd(p\ell,q-1)=2$, so the image of the $n$th-power map is precisely the subgroup of squares. Hence $\lambda$ is a nonsquare.
\end{proof}

This excludes, in particular, a square constacyclic multiplier that is not an $n$th power, a possibility that need not be excluded merely from the factorization of $x^n-\lambda$.

\subsection{Sufficiency of the multiplier and length conditions}
The next lemma provides roots for a fixed multiplier, rather than choosing the multiplier after the root.
\begin{lemma}\label{lem:prescribed}
Let $\ell$ be an even divisor of $q+1$, and let $\lambda$ be any nonsquare in $\F_q^*$. Put $\mu^p=\lambda$ and $n=p\ell$. There exists $\alpha\in\F_{q^2}^*$ satisfying
\[
\alpha^\ell=\mu,\qquad \ord(\alpha\F_q^*)=\ell.
\]
\end{lemma}
\begin{proof}
Choose a primitive element $\xi$ of $\F_{q^2}$ and put $\gamma=\xi^{q+1}$. Since $\mu$ is a nonsquare, write $\mu=\gamma^b$ with $b$ odd. The congruences
\[
a\equiv b\pmod{q-1},\qquad a\equiv1\pmod\ell
\]
have a solution because $\gcd(q-1,\ell)=2$. For $\alpha=\xi^{a(q+1)/\ell}$, the two required properties follow immediately.
\end{proof}

\begin{theorem}\label{thm:quad}
Suppose $\ell\ge2$, $\ell\mid q+1$ is even, $\lambda$ is a nonsquare, and $\alpha$ satisfies Lemma~\ref{lem:prescribed}. Let $f=M_\alpha$ and $n=p\ell$. Whenever the parameters are in the nontrivial range, the two $\lambda$-constacyclic codes with
\[
g=f^2\qquad\text{or}\qquad h=f^2
\]
are MDS symbol-pair codes of parameters
\[
[n,n-4,6]_q\qquad\text{and}\qquad[n,4,n-2]_q,
\]
respectively.
\end{theorem}
\begin{proof}
For the first code, the parity-check columns over $\F_q$, written using two field components in $\F_{q^2}$, are equivalent to
\[
H_i=(\alpha^i,t\alpha^i),\qquad t=i\bmod p.
\]
Two such columns are proportional over $\F_q$ only if their indices are congruent modulo $p$ and modulo $\ell$, hence only for the same position. By shifting the codeword (the constacyclic shift preserves pair weight), any dependence involving two adjacent columns may be tested with the adjacent positions zero and one. If a third column is $aH_0+bH_1$ with $a,b\ne0$, then
\[
\alpha^j=a+b\alpha,\qquad j\alpha^j=b\alpha.
\]
It follows that $ja+(j-1)b\alpha=0$, impossible since $1,\alpha$ are independent over $\F_q$. Four consecutive columns are independent because the generator degree is four: a word supported on four consecutive positions could be shifted to a polynomial of degree at most three. Thus pair weight at most five is excluded.

For the code with $h=f^2$, all words have the trace representation
\[
c_i=\Tr_{q^2/q}((a+bt)\alpha^{-i}),\qquad a,b\in\F_{q^2}.
\]
Indeed these sequences are annihilated by $h(T)$; the map from $(a,b)$ is injective since for any fixed $t$ the powers $\alpha^{-i}$ run through $\ell$ distinct projective classes and there are at least two such classes. Hence the trace representation has dimension four. The extension of the sequence to index $n$ satisfies $c_n=\lambda^{-1}c_0$, so the zero-pair test at the last position is unchanged.

For any $t\in\F_p$, the zero-pair equations for $z=\alpha^{-i}$ are
\[
\Tr_{q^2/q}((a+bt)z)=0,\qquad
\Tr_{q^2/q}(\alpha^{-1}(a+b(t+1))z)=0.
\]
By nondegeneracy of the trace pairing the two coefficients must be dependent over $\F_q$. In any fixed basis of $\F_{q^2}$, their determinant is a polynomial in $t$ of degree at most two. If $b\ne0$, its leading coefficient is the nonzero determinant of $b$ and $\alpha^{-1}b$. If $b=0$ and $a\ne0$, it is a nonzero constant. Thus there are at most two values of $t$ at which a zero pair is possible. At each such $t$, the two linear forms do not both equal zero, and the projective classes $\F_q\alpha^{-i}$ for this residue class are distinct. Therefore at most one position yields a zero pair for that $t$. Every nonzero word has at most two zero pairs, proving the MDS property.
\end{proof}

\begin{lemma}\label{lem:twoirreduc}
For $\ell=2$ and nonsquare $\lambda$, all codes generated by $(x^2-\mu)^e$ with $2\le e\le p-2$ are MDS symbol-pair codes. Their parameters are
\[
[2p,2(p-e),2e+2]_q.
\]
\end{lemma}
\begin{proof}
Put $b=p-e$ and let $\alpha^2=\mu$. The trace representation of the code with check polynomial $(x^2-\mu)^b$ is $c_i=\Tr_{q^2/q}(P(t)\alpha^{-i})$, where $P\in\F_{q^2}[t]$ has degree less than $b$. After nonzero coordinate scalings, each of the two residue classes modulo two is described by an independent polynomial over $\F_q$ of degree less than $b$. Independence follows because the trace functionals with coefficients $1$ and $\alpha^{-1}$ are linearly independent. For nonzero polynomials on both classes, each of the two starting classes permits at most $b-1$ zero pairs. If one polynomial is identically zero, each zero of the other permits two zero pairs, again at most $2b-2=k-2$. This proves the claim. This short-length family is also covered by the general distance computations of Dinh et al.~\cite{Dinh2p}.
\end{proof}

\subsection{Classification for multipliers without an \texorpdfstring{$n$}{n}th root}\label{sec:consta}
\begin{theorem}\label{thm:classification}
Fix an odd prime power $q=p^m$, an integer $n$ divisible by $p$ and $\lambda\in\F_q^*$ with $\lambda\notin(\F_q^*)^n$. Nontrivial repeated-root $\lambda$-constacyclic MDS symbol-pair codes exist exactly for the following parameters:
\begin{center}
\begin{tabular}{@{}lll@{}}
\toprule
Restriction & Dimension $k$ & Pair-distance $d_p$\\
\midrule
$n=2p$, $\lambda$ nonsquare, $p\ge5$ &
$2b$, $2\le b\le p-2$ & $2p-2b+2$\\[2pt]
$n=p\ell$, $4\le\ell\mid q+1$, $\ell$ even, $\lambda$ nonsquare &
$4$ & $n-2$\\
same & $n-4$ & $6$\\
same, $p=3$ & $n-8$ & $10$\\
\bottomrule
\end{tabular}
\end{center}
The last row duplicates the dimension-four parameters when $\ell=4$. The list applies to every prescribed nonsquare multiplier and every even divisor of $q+1$ in the indicated range.
\end{theorem}
\begin{proof}
Necessity follows from Lemmas~\ref{lem:types}, \ref{lem:quotient} and Corollary~\ref{cor:necessarydiv}. Sufficiency follows from Lemma~\ref{lem:twoirreduc} and Theorems~\ref{thm:quad} and~\ref{thm:ten}, using Lemma~\ref{lem:prescribed} for each prescribed multiplier. For $p=3,\ell=2$ the nontrivial dimension and redundancy restrictions are incompatible. For $\ell=4,p=3$ the additional distance-ten parameters reduce to the first quadratic check-polynomial case, and are indeed realized by Theorem~\ref{thm:ten}.
\end{proof}

In particular, the nonsquare and divisibility conditions in Theorem~\ref{thm:classification} are necessary whenever the multiplier does not admit an $n$th root in $\F_q$.
\subsection{General length bounds}
\begin{theorem}\label{thm:allbounds}
Every repeated-root constacyclic MDS symbol-pair code in the parameter range under consideration satisfies
\[
n\le\frac{p(q^2-1)}2.
\]
If $d_p\ne6$, then $n\le p(q+1)$. For $k\ge6$, the preliminary distance-dependent length bounds are given in Table~\ref{tab:preliminary}.
\end{theorem}
\begin{table}[htbp]
\centering
\caption{Preliminary length bounds for dimension $k\ge6$.}\label{tab:preliminary}
\begin{tabular}{@{}cll@{}}
\toprule
$d_p$ & $p=3,\ m\ge2$ & $p\ge5$\\\midrule
5 & $3(q-1)$ & $p(q-1)$\\
6 & $3(q^2-1)/2$ & $p(q^2-1)/2$\\
7 & $3(q+1)$ & $p(q-1)$\\
8 & $3(q-1)$ & $p(q-1)$\\
9 & $3(q-1)$ & $3p$\\
10 & $3(q+1)$ & $p(q-1)$\\
11 & -- & $2p$\\
12 & $3(q+1)$ & $3p$\\
$\ge13$ & -- & $2p$\\
\bottomrule
\end{tabular}
\end{table}
\begin{proof}
If $\lambda\notin(\F_q^*)^n$, Theorem~\ref{thm:classification} yields $n\le p(q+1)\le p(q^2-1)/2$. For $k\ge6$ and $p\ge5$, a length exceeding $2p$ in this case requires $d_p=6$. When $p=3$ and $k\ge6$, only distances six and ten can occur, with $n\le3(q+1)$. Hence all the asserted bounds hold in this case.

Suppose instead that $\lambda\in(\F_q^*)^n$. Normalize to multiplier one by Lemma~\ref{lem:extension}. Lemma~\ref{thm:low} gives the global bounds for $k=3,4,5$, including the exceptional length nine. In what follows assume $k\ge6$.

\emph{Distance six.}
If $p\ge5$ and $A_0=0$, Lemmas~\ref{lem:fullnofull} and~\ref{lem:full} show that $\ell\le3$ (indeed $r=4$ and $r\le2E$ already exclude $\ell\ge4$). In all remaining cases the multiplicity lists of Lemma~\ref{lem:miss} and Theorem~\ref{thm:three} show that every root of $g$ belongs to $\F_{q^2}$. Since its multiplicity is at most $p$, Lemma~\ref{lem:period} gives $\ell\mid q^2-1$.

It remains to exclude $\ell=q^2-1$. When all roots are rational, $\ell\mid q-1$. If $g$ is the square of an irreducible quadratic, the parity-check columns have the form $(\alpha^i,t\alpha^i)$ over $\F_{q^2}$, where $t=i\bmod p$. At a shift of $p(q+1)$ these columns are proportional over $\F_q$, impossible. The only remaining form is
\[
g(x)=(x-\beta)^2 M_{\delta}(x),
\]
where $M_{\delta}$ is irreducible of degree two. Scaling the coordinates by $\beta^{-i}$ reduces the parity-check columns to $(1,t,\alpha^i)$ with $\alpha=\delta/\beta$. The absence of proportional columns implies $\ord(\alpha)=\ell$. If $\ell=q^2-1$, let $z=2\alpha-1\ne0$. There is an index $j$ with $j\equiv2\pmod p$ and $\alpha^j=z$. Its column is $2h_1-h_0$. The three indicated columns include an adjacent pair and are dependent on a support of pair weight at most five. This is impossible for $d_p=6$. A proper divisor of $q^2-1$ is at most $(q^2-1)/2$, proving the result.

\emph{Other distances.}
If $p\ge5$ and $A_0=0$, Lemmas~\ref{lem:fullnofull} and~\ref{lem:full} yield the bounds at $d_p=9,11,12$ and $d_p\ge13$. For the remaining distances with $A_0=0$, either $\ell\le3$, or $r\le8$ and $\ell\le r$. More precisely, for $\ell\ge4$ and $r\le8$, $r\le2E$ gives $\ell\le r-E+1\le5$; the inequality in Lemma~\ref{lem:fullnofull} forces $\ell\le4$ (if $\ell\ge5$, the additional positive multiplicity reduces the bound on $r$ to a contradiction). Thus $\ell\le q-1$ since $q\ge5$.

Consider first the remaining case $A_0>0$ for $q=3$. The multiplicity lists show $\ell\mid8$. Let $D$ be the redundancy in Lemma~\ref{lem:ordinary}. If the simple-root code has dimension at least two, shortening to dimension two gives $D+2\le4$. Thus only $r=3$ is possible and $\ell\mid2$. Otherwise the simple-root dimension is one, so $\ell=D+1\le6$, giving $\ell\le4$. Consequently $n\le12$ in both cases.
For the remaining case $q\ge5$ and $A_0>0$, the simple-root code of Lemma~\ref{lem:ordinary} has Hamming MDS dual dimension $D\le5$. In all the lists, the roots have degrees at most two (each group of equal multiplicity has size at most two), so $\ell\mid q^2-1$. An odd-field Hamming MDS code of dimension three has length at most $q+1$: the corresponding projective arc has at most $q+2$ points by counting the lines through one of them; equality would mean every line meets the arc in zero or two points, contradicting its odd size by counting the lines through an external point. For dimension two the projective line gives the same bound. By shortening to dimension three when $D\ge3$, we obtain $\ell\le q+D-2\le q+3$. The values $q+2,q+3$ cannot divide $q^2-1$ for $q\ge9$; for $q\ge5$, $p\ge5$ gives $D\le4$, so only $q+2$ needs to be excluded. Consequently $\ell\le q+1$.

When $D=4$ and $q\ge5$, the classical nonexistence of cyclic Hamming MDS codes of even dimension $4$ and length $q+1$ over odd fields (MacWilliams and Sloane~\cite[p.~324]{MS}; see also Roth and Lempel~\cite{RL}) excludes $\ell=q+1$. Since $p\nmid\ell$, in this case $\ell\le q-1$. Lists $(2,1)$ and $(3,2,1)$ have only rational roots, giving $\ell\mid q-1$.

The only additional case for $p\ge5$ is the list $(3,1,1)$, of redundancy five. If all roots are rational, again $\ell\mid q-1$. Otherwise normalize the triple root to one and write parity-check columns as $(1,t,t^2,z)$, where $t=i\bmod p$ and $z=\alpha^i$. If $\ell=q+1$, the order of $\alpha$ is $q+1$ by the absence of proportional columns. Select $u\in\F_p\setminus\{0,1,-1\}$. Four positions with second coordinates $0,1,u,u+1$ can be chosen in two adjacent pairs with third-field components $z,\alpha z,w,\alpha w$. The unique dependence in the first three rows, up to a scalar, has coefficients proportional to
\[
-(u-1),\quad u+1,\quad -(u+1),\quad u-1.
\]
It extends to the last field component if
\[
\frac wz=\frac{(u+1)\alpha-(u-1)}{(u+1)-(u-1)\alpha}.
\]
The numerator and denominator are nonzero and their quotient has norm one because $\alpha^q=\alpha^{-1}$. Thus it belongs to $\langle\alpha\rangle$. The Chinese remainder theorem gives the required four positions, yielding a word of pair weight at most six, which contradicts $d_p=7$. Therefore $\ell\le q-1$ for this case as well.

For $p=3$ and $q\ge9$, the lists for $r=7,8$ have $D=4$, and those for $r=5,10$ have $D=3,5$, respectively. Theorem~\ref{thm:three} excludes distance eleven and distances at least thirteen. This establishes every entry of Table~\ref{tab:preliminary} (the entry at distance ten also includes the non-normalizable multiplier case handled above). For $p\ge5$ the bounds at distances other than six are at most $p(q+1)$, and the same is true when $p=3$. This completes the proof.
\end{proof}

\begin{corollary}\label{cor:F3}
Over $\F_3$, the possible parameters of repeated-root constacyclic MDS symbol-pair codes in the stated range are precisely
\[
[6,3,5]_3,\quad [9,5,6]_3,\quad [12,4,10]_3,\quad
[12,7,7]_3,\quad [12,8,6]_3.
\]
\end{corollary}
\begin{proof}
If $\lambda\notin(\F_3^*)^n$, Theorem~\ref{thm:classification} gives $\ell=4$ and the parameter sets $[12,4,10]_3$ and $[12,8,6]_3$, both realized for $\lambda=-1$. Otherwise normalize the multiplier to one.
The low-dimensional restrictions follow from Lemma~\ref{thm:low} and Theorem~\ref{thm:exp}. For $k\ge6$, the lists of Theorem~\ref{thm:three} imply $\ell\mid8$. At $r=4$ use Theorem~\ref{thm:allbounds}. At other redundancies let $B$ be the Hamming MDS code of Lemma~\ref{lem:ordinary}. If its dimension is at least two, shortening to dimension two yields $D+2\le4$; hence $D\le2$ and only $r=3$ is possible, for which all roots are rational and $\ell\mid2$. If its dimension is one, then $\ell=D+1\le6$, so $\ell\mid8$ gives $\ell\le4$. This permits $r=5$ or $6$ when $k\ge6$ and $\ell=4$, but $r=6$ requires only rational roots and is excluded. The parameter sets $[6,3,5]_3$ and $[9,5,6]_3$ are realized as in Lemma~\ref{thm:low} and Theorem~\ref{thm:exp}. For $[12,8,6]_3$ and $[12,7,7]_3$,  choose $\alpha\in\F_9$ with $\alpha^2=-1$. The length-twelve generators $(x-1)^2(x^2+1)$ and $(x-1)^3(x^2+1)$ give distances six and seven, respectively. The former follows from Lemma~\ref{lem:exactcriterion}, since $1+2(\alpha-1)\notin\langle\alpha\rangle$. For the latter, each occupied residue class modulo three has coefficient sum zero. The root $\alpha$ also forces $\sum_i c_i\alpha^i=0$. Three or fewer positions in one class cannot satisfy both conditions since any line in $\F_9$ contains at most two points of the norm-one conic. Thus a word of pair weight at most six would have to consist of two adjacent pairs, or a single run of at most five positions. The latter is impossible by the generator degree. In the former case the pairs begin in the same residue class; their coefficients are $a,b,-a,-b$, giving $(a+b\alpha)(x-y)=0$ for distinct starting powers $x,y$. Since $\alpha\notin\F_3$, this is impossible.
\end{proof}

\subsection{The arithmetic criterion at distance six}
The following arithmetic criterion gives the exact maximum at distance six for a fixed field.

For $\alpha\in\F_{q^2}^*\setminus\F_q$, write $G_\alpha=\langle\alpha\rangle$. Put
\begin{equation}\label{eq:admissible}
\mathcal A_q=\left\{\alpha\in\F_{q^2}^*\setminus\F_q:
1+j(\alpha-1)\notin G_\alpha\ \text{for all }j\in\F_p\setminus\{0,1\}\right\}.
\end{equation}

\begin{lemma}\label{lem:exactcriterion}
For $\alpha\in\F_{q^2}^*\setminus\F_q$ of order $\ell$, the length-$p\ell$ code with generator $(x-1)^2M_\alpha(x)$ is MDS of pair-distance six if and only if $\alpha\in\mathcal A_q$.
\end{lemma}
\begin{proof}
Use parity-check columns $(1,i\bmod p,\alpha^i)$. Distinct columns are not proportional by the Chinese remainder theorem, and four consecutive columns are independent by the generator degree. An affine point of the line through two adjacent columns equals a third column precisely when, after a cyclic shift, its second coordinate is $j\in\F_p\setminus\{0,1\}$ and its third coordinate equals $1+j(\alpha-1)\in\langle\alpha\rangle$. Existence of the corresponding index is ensured by the Chinese remainder theorem because $\gcd(p,\ell)=1$. A dependent triple with an adjacent pair is the only remaining support type of pair weight at most five. This proves both implications.
\end{proof}

\begin{theorem}\label{thm:exactreduction}
For every odd $q$,
\begin{equation}\label{eq:exactreduction}
\boxed{
N(q,6)=p\max_{\alpha\in\mathcal A_q}\ord(\alpha).
}
\end{equation}
In particular,
\[
2p(q-1)\le N(q,6)\le p(q^2-1)/2.
\]
\end{theorem}
\begin{proof}
To show $\mathcal A_q\ne\varnothing$, choose $\gamma$ primitive in $\F_q$ and $\alpha\in\F_{q^2}$ with $\alpha^2=\gamma$. Its order is $2(q-1)$, and
\[
G_\alpha=\F_q^*\cup\alpha\F_q^*.
\]
For $j\in\F_p\setminus\{0,1\}$, both coefficients of $1+j(\alpha-1)=(1-j)+j\alpha$ are nonzero. Thus this element cannot belong to either of the two displayed sets. Consequently $\alpha\in\mathcal A_q$, and Lemma~\ref{lem:exactcriterion} gives the lower bound $2p(q-1)\ge p(q+1)$.

Every code of length exceeding $p(q+1)$ must have distance six and admit cyclic normalization, by Theorem~\ref{thm:allbounds} and Theorem~\ref{thm:classification}. After normalization, the degree-four lists in Lemma~\ref{lem:miss} and Theorem~\ref{thm:three}, or the small-length cases of Lemmas~\ref{lem:fullnofull} and~\ref{lem:full}, show that every code of length exceeding $p(q+1)$ has generator $(x-\beta)^2M_\delta(x)$ with $\beta\in\F_q^*$ and $M_\delta$ irreducible quadratic. Scaling by the rational root $\beta$ gives $(x-1)^2M_\alpha(x)$ for $\alpha=\delta/\beta$. Its order is exactly $\ell=n/p$ by the absence of proportional parity-check columns. Lemma~\ref{lem:exactcriterion} gives $\alpha\in\mathcal A_q$. Thus no longer code than the right-hand side of~\eqref{eq:exactreduction} exists. All orders on that side are realized by codes with multiplier one, proving equality.
\end{proof}

Formula~\eqref{eq:exactreduction} is an exact arithmetic reduction. Since $N(q,6)\ge p(q+1)$, Theorem~\ref{thm:allbounds} shows that $N(q,6)$ is also an upper bound on the length at any other distance.

\begin{corollary}\label{cor:prime}
For $q=p\ge7$ prime,
\[
2p(p-1)\le N(p,6)\le\frac{p(p^2-1)}3.
\]
For the two smallest odd prime fields,
\[
N(3,6)=12,\qquad N(5,6)=40.
\]
\end{corollary}
\begin{proof}
Suppose $q=p$ and $\alpha$ has order $(q^2-1)/2$. Its subgroup consists of all squares in $\F_{q^2}^*$. Let $\eta$ be the quadratic character of $\F_q$. Then
\[
\chi(1+t(\alpha-1))=
\eta\bigl(N_{q^2/q}(1+t(\alpha-1))\bigr).
\]
The polynomial on the right inside $\eta$ is quadratic with leading coefficient $A=N_{q^2/q}(\alpha-1)\ne0$ and nonzero discriminant. It has no root in $\F_q$, as $\alpha\notin\F_q$. Completing the square, the elementary quadratic character sum is $-\eta(A)$; the identity $\sum_{x\in\F_q}\eta(x^2-c)=-1$ for $c\ne0$ follows by counting $(x-y)(x+y)=c$. Thus at least $(q-1)/2$ elements of the affine line are squares. For $q\ge7$ this is at least three, whereas~\eqref{eq:admissible} permits exactly the two squares at $t=0,1$. The order $(q^2-1)/2$ is impossible. Since the order $q^2-1$ is likewise impossible (the subgroup would contain all nonzero elements), every admissible order is at most $(q^2-1)/3$.

For $q=5$, an element of order twelve satisfies $\alpha^6=-1$, so $\alpha^5=-\alpha^{-1}$. Since $\alpha^2$ has order six, $\alpha^2+\alpha^{-2}=1$, giving $(\alpha+\alpha^5)^2=-1=4$. Thus its trace is $2$ or $-2$, both nonsquares in $\F_5$. Its norm is $-1$, and $N_{25/5}(\alpha-1)=-\Tr_{25/5}(\alpha)$ is a nonsquare. The quadratic character sum is therefore one, yielding three square values on the line and again violating~\eqref{eq:admissible}. The largest possible order after excluding twenty-four and twelve is eight; it is attained by the construction in Theorem~\ref{thm:exactreduction}. The result for $q=3$ follows from the same lower bound and Theorem~\ref{thm:allbounds}.
\end{proof}

\subsection{A parity consequence}
Every code in Theorem~\ref{thm:classification} has even pair-distance. Hence an odd pair-distance forces $\lambda\in(\F_q^*)^n$ and the code is diagonally equivalent over $\F_q$ to a cyclic code.

\section{Length bounds in characteristic three}\label{sec:charthree}
Throughout this section, $q=3^m$.

\subsection{Low dimensions and large distances}
\begin{lemma}\label{lem:three_low}
For $q=3^m$, $m\ge2$, dimensions $k=3,4,5$ admit a nontrivial length-$3\ell$ code, provided $3\ell\ge k+3$, exactly under the following conditions:
\[
\begin{array}{c|l}
k&\text{condition on }\ell\\\hline
3&\ell\mid q-1\\
4&\ell\mid q-1\text{ or }\ell\mid q+1\\
5&\ell\mid q-1\text{ or }\ell\text{ is an odd divisor of }q+1
\end{array}
\]
The exceptional length nine with dimension five also exists.
\end{lemma}
\begin{proof}
Necessity follows from Lemma~\ref{thm:low} and Theorem~\ref{thm:classification}. For divisors of $q-1$, the check-polynomial constructions in Lemma~\ref{thm:low} work with an element of order $\ell$ rather than a primitive element, including dimension five when $\ell>2$. For dimension four and divisors of $q+1$, use the quadratic check-polynomial constructions in Theorem~\ref{thm:quad} or the corresponding multiplier-one construction for odd $\ell$.

It remains to show sufficiency in dimension five for an odd divisor $\ell>2$ of $q+1$. Choose $a$ of order $\ell$ in the norm-one group and use $h=(x-1)M_a^2$ as check polynomial. The words have the form $B+\Tr_{q^2/q}((c+dt)a^i)$, where $t=i\bmod3$. If $B=0$, the dimension-four bound shows that at most two zero pairs occur. If $B\ne0$, for each $t$ the two affine trace equations are either independent, giving at most one solution, or their coefficients must be equal to be dependent and have a solution. Equality is possible for at most one $t$ unless the word is constant. Translate that $t$ to zero, so $c\ne0$ and $d=(a^{-1}-1)c$. The zero-pair equation at zero becomes $\Tr(y)=-B$ for $y\in c\langle a\rangle$. It has at most two solutions, since $N(y)=N(c)$ is fixed. At the other two residues, after changing the power variable within the same coset, the equations are $\Tr(y)=-B$ together with $\Tr(Cy)=-B$ or $\Tr(C^qy)=-B$, where $C=2a-a^2$. If the first equation has two solutions in the coset, they are conjugate and satisfy $y^q/y\in\langle a\rangle$. But either additional equation would force $y^q/y=-a^2$ or $-a^{-2}$, because $C-1=-(a-1)^2$. Neither is in the odd-order subgroup. Thus there are at most three zero pairs in total, proving the MDS property.
\end{proof}

\begin{corollary}\label{cor:threehigh}
For $q=3^m$, $m\ge2$, the maximum at distance eleven is 12 if $m$ is even, and no code exists otherwise. For each $d\ge13$, the exact maximum is the largest member of
\[
 \{d+k-2: k=3,4,5,\ d+k-2=3\ell, \ell\text{ satisfies Lemma~\ref{lem:three_low}}\};
\]
an empty set denotes nonexistence.
\end{corollary}
\begin{proof}
Theorem~\ref{thm:three} excludes these distances when $k\ge6$. At distance eleven the only possible multiple of three with $k=3,4,5$ is 12, corresponding to $k=3$ and $4\mid q-1$. The general formula follows by the MDS identity and Lemma~\ref{lem:three_low}.
\end{proof}

\subsection{Refinement at distance twelve}

\begin{theorem}\label{thm:three12}
Let $q=3^m$, $m\ge2$. Then
\[
N(q,12)\le3(q-1).
\]
The bound is attained for every $m\ge3$ by the family of Theorem~\ref{thm:three12family}.
\end{theorem}
\begin{proof}

By the earlier bounds it is enough to exclude length $3(q+1)$, since $3q$ has repetition exponent at least two and cannot occur here. The dimension is at least six, so by Theorem~\ref{thm:classification} we may normalize to a cyclic code. By the multiplicity classification it has two triple roots, one double root, and two simple roots. Normalize the unique double root to one. As only $\pm1$ of the roots of unity of order dividing $q+1$ are rational, the triple roots must be a conjugate pair $a,a^{-1}$ and the simple roots another conjugate pair $b,b^{-1}$.

Put $N=3(q+1)/2$. At length $2N$, a root contributes a sign $\pm1$ to its $N$th power. If the signs of both conjugate pairs are positive, $x^N-1$ belongs to the code and has pair weight four. If both are negative, $(x^N+1)(x-1)^2$ belongs and has pair weight at most eight. If the triple pair sign is positive and the simple pair negative, $(x^N-1)M_b(x)$ belongs and has pair weight at most eight. These observations use $3\mid N$ so the binomial factors have root multiplicity at least three. All are contradictions. Hence $a^N=-1$, $b^N=1$. If the image of $a$ in the quotient of the norm-one group by $\{\pm1\}$ has order less than $(q+1)/2$, choose $0<i<N$ divisible by three with $a^i=\epsilon\in\{\pm1\}$. Then $(x^N-1)(x^i-\epsilon)$ belongs to the code, has at most four nonzero positions and is nonzero. Similarly, if $\ord(b)<(q+1)/2$, choose $0<i<N$ divisible by three with $b^i=1$; $(x^N+1)(x^i-1)$ gives a contradiction. Thus $a$ has order $q+1$ (its $N$th power is negative) and $b=a^e$ with $\gcd(e,q+1)=2$.

For $q\ge27$, the simple-root Hamming MDS condition implies that the $q+1$ points with coordinates $(1,z,z^{-1},z^e,z^{-e})$, $z\in\langle a\rangle$, form an arc in $\mathrm{PG}(4,q)$, written over the splitting field. Project from the points with $z=1,-1$. The remaining $q-1$ points have coordinates
\[
 (z-z^{-1},z^e-1,z^{-e}-1).
\]
They lie on a nonsingular conic by Ball and Lavrauw~\cite[Corollary 10]{BallLavrauw}. The map $z\mapsto-z$ induces the reflection of the first coordinate, so the conic equation must have the form $AX^2+BY^2+CYZ+DZ^2=0$, $A\ne0$. (The alternative antisymmetric equation is reducible.) Substitution gives
\[
 A(z-z^{-1})^2+B(z^e-1)^2+C(z^e-1)(z^{-e}-1)
       +D(z^{-e}-1)^2=0.
\]
This holds also at $z=\pm1$. Independence of the characters of the cyclic group implies that the exponent $2$ must agree modulo $q+1$ with one of $\pm e,\pm2e$. If $2e\equiv\pm2$, either $e\equiv\pm1$ (impossible by parity) or $e\equiv(q+1)/2\pm1$. In the latter case, on the subgroup of even powers, $z^e=z^{\pm1}$, giving at least five simple-root columns in a space of dimension at most three. This contradicts the arc property. Consequently $e\equiv\pm2$. For $q=9$ the same conclusion holds directly: the only choices up to inversion are $e=2,4$, and $e=4$ gives the same dependence on even powers.

Now use the support $\{0,1,2,3,N,N+1,N+2,j\}$, where $j\equiv0\pmod3$ and $j\equiv1\pmod{q+1}$. It has at most eight positions in at most three runs. The powers of $a$ in residue classes one and two are respectively $a,-a$ and $a^2,-a^2$. Put the same coefficients on each of these antipodal pairs, with class sum one. Their first and inverse moments are zero; their combined second and inverse-second moments are $a^2+a^4$ and $a^{-2}+a^{-4}$. In class zero the four powers are $1,-1,a^3,a$. Choose the four coefficients to have sum one, first and inverse moments zero, and second moment $-(a^2+a^4)$. The four equations form an invertible Vandermonde system over the splitting field (exponents $-1,0,1,2$). Its solution is over $\F_q$: conjugation interchanges the first and inverse moments and the second moment equation with the inverse-second equation, which follows from the identity below. For the four class-zero powers, the second elementary symmetric function is $a^4-1$ and their product is $-a^4$. Dividing their monic quartic by $z^2$ and summing with the chosen coefficients gives the inverse-second moment $-(a^{-2}+a^{-4})$. All conditions at the triple roots $a,a^{-1}$ and the double root one now hold classwise or by the equality of class sums, and the two simple-root equations hold globally. Thus a nonzero word of pair weight at most eleven exists. This contradiction proves the upper bound.

\end{proof}

\subsection{Summary of the bounds and attaining examples}
\begin{theorem}\label{thm:main3}
Let $q=3^m$ with $m\ge2$. At minimum pair-distances $5\le d\le12$, the length bounds are given in Table~\ref{tab:main3}. A dash denotes nonexistence.
\end{theorem}
\begin{table}[htbp]
\centering
\caption{Length bounds for characteristic three ($m\ge2$).}\label{tab:main3}
\begin{tabular}{@{}cl@{}}
\toprule
$d_p$ & Upper bound on $n$\\\midrule
5 & $3(q-1)$\\
6 & $3(q^2-1)/2$\\
7 & $3(q+1)$\\
8 & $3(q-1)$\\
9 & $3(q-1)$\\
10 & $3(q+1)$\\
11 & $12$ if $m$ is even; -- otherwise\\
12 & $3(q-1)$\\
\bottomrule
\end{tabular}
\end{table}
\begin{proof}
For $k\ge6$, Theorem~\ref{thm:allbounds} gives the bounds at distances five through ten. At distance twelve, Theorem~\ref{thm:three12} sharpens the preliminary bound. If $3\le k\le5$, then $n=d+k-2\le d+3$, which does not exceed the stated bounds. Distance eleven is treated in Corollary~\ref{cor:threehigh}.
\end{proof}

\begin{example}\label{ex:charthree}
Let $q=9$, take $a=1+u$ with $u^2=-1$ in $\F_9$, and take a root $\xi$ of $X^4+X+2$ in $\F_{81}$. Here $\ord(a)=8$ and $\ord(\xi)=80$. For $\beta\in\F_{81}\setminus\F_9$, write $M_\beta(x)$ for its monic minimal polynomial over $\F_9$. The following codes attain the corresponding bounds of Table~\ref{tab:main3}. The multiplier is $\xi^{30}$ at distance ten and $1$ at the other distances.
\[
\begin{array}{c|l}
[n,k,d]_9 & g(x)\\ \hline
{[24,21,5]_9} &(x-1)^2(x-a)\\
{[120,116,6]_9} &(x-1)^2M_{\xi^{14}}(x)\\
{[30,25,7]_9} &(x-1)^3M_{\xi^8}(x)\\
{[24,18,8]_9} &(x-1)^3(x-a)^2(x-a^2)\\
{[24,17,9]_9} &(x-1)^3(x-a)^2(x-a^2)(x-a^3)\\
{[30,22,10]_9} & M_{\xi}(x)^3M_{\xi^{-7}}(x)\\
{[12,3,11]_9} & (x^{12}-1)/((x-1)^2(x-a^2))\\
{[24,14,12]_9} &(x-1)^2(x-a)^3(x-a^2)^3(x-a^3)(x-a^{-1})
\end{array}
\]
\end{example}

In particular, all entries of Table~\ref{tab:main3} are attained over $\F_9$. The infinite families in Section~\ref{sec:constructions} give further tightness results at distances at least eight.

\section{Length bounds in characteristics at least five}\label{sec:pge5}
\label{sec:fixed}
Throughout this section $p\geq5$ and $q=p^m$.

\subsection{Low-dimensional length characterization}
\begin{lemma}\label{lem:lowlengths}
Let $p\ge5$ and $k\in\{3,4,5\}$. Over all constacyclic multipliers, a nontrivial MDS symbol-pair code of length $n$ and dimension $k$ exists if and only if $n=p\ell$, $p\ell\ge k+3$, and the following condition holds:
\[
\begin{array}{c|l}
 k&\text{condition on }\ell\\ \hline
 3&\ell\mid q-1\\
 4&\ell\mid q-1\text{ or }\ell\mid q+1\\
 5&\ell=1,2\text{ or }(\ell=3\text{ and }3\mid q-1).
\end{array}
\]
\end{lemma}
\begin{proof}
The repetition restriction follows from Theorem~\ref{thm:exp} and scalar extension. For normalizable multipliers, the necessity proof of Lemma~\ref{thm:low} shows the stated divisibilities: for $k=3$ and $\ell>1$ the two check roots are rational, and for $k=4$ and $\ell>2$ they are either rational or a conjugate pair with projective order $\ell\mid q+1$. For $k=5$, that proof gives $\ell\le3$, with two rational roots when $\ell=3$. For non-normalizable multipliers, Theorem~\ref{thm:classification} yields only the dimension-four case with $\ell\mid q+1$ among these dimensions.

For $\ell=1$, the check polynomial $(x-1)^k$ gives the length-$p$ code of evaluations of polynomials of degree less than $k$ on $\F_p$. A nonzero such polynomial has at most $k-1<p$ roots, yielding at most $k-2$ zero adjacent pairs. For $\ell>1$ dividing $q-1$, the check-polynomial constructions in Lemma~\ref{thm:low} work with a root $\gamma$ of order $\ell$ rather than a primitive element of $\F_q$. For $k=5$, the construction there works for $\ell=2$ or $3$. For $k=4$ and an even divisor $\ell$ of $q+1$, use Theorem~\ref{thm:quad}. For an odd divisor $\ell>1$ of $q+1$, choose $\alpha$ of order $\ell$ in $\F_{q^2}$; its projective order is also $\ell$ since $\gcd(\ell,q-1)=1$. The trace proof for $h=M_\alpha^2$ in Theorem~\ref{thm:quad} applies without change with $\lambda=1$. These constructions cover all permitted lengths.
\end{proof}

\subsection{Distances five and six}
The upper bounds at distances five and six are $p(q-1)$ and $p(q^2-1)/2$, respectively. The following examples attain these bounds over $\F_{25}$.
\begin{example}
Let $\F_{25}=\F_5[u]$ with $u^2=2$ and let $a=3+u$. The length-$120$ code generated by $(x-1)^2(x-a)$ has parameters $[120,117,5]_{25}$.
\end{example}
\begin{example}\label{ex:six}
Let $\F_{25}=\F_5[u]$ with $u^2=2$. The code of length $1560$ generated by
\[
g(x)=(x-1)^2(x^2-x+1+4u)
\]
has parameters $[1560,1556,6]_{25}$ and attains the upper bound $5(25^2-1)/2$.
\end{example}
\subsection{A sharper bound at distance seven}

We first record two geometric facts. By Ball and Lavrauw~\cite[Corollaries 10 and 11]{BallLavrauw}, for odd $q\ge25$ every planar arc of size $q-1$ or $q-2$ lies on a nonsingular conic. Also, a set of $q-1$ points forming an arc in $\mathrm{PG}(3,q)$ lies on a twisted cubic: project from any one point and use the planar result. More explicitly, choose six points and the unique normal rational curve through them (see Harris~\cite[Theorem 1.18]{Harris}). After a projectivity, two of these points are the endpoints $(1,0,0,0)$ and $(0,0,0,1)$ of the standard twisted cubic. Projection from each endpoint gives a unique conic through the other five projected points. Thus a remaining arc point with coordinates $X_i$ satisfies $X_0X_2=X_1^2$ and $X_1X_3=X_2^2$. It cannot be on the line through the two endpoints, so $X_1X_2\ne0$, and it lies on the twisted cubic.

If an arc of size $q-1$ consists of the successive powers of a diagonal projectivity with distinct diagonal entries over $\F_q$, lying on a conic or twisted cubic, then those entries are proportional to
\[
1,a,a^2\quad\text{or}\quad 1,a,a^2,a^3,
\]
respectively, for a primitive $a\in\F_q$. Indeed, the projectivity preserves the normal rational curve, by uniqueness through the requisite number of arc points. On the parametrizing projective line its order is $q-1$, since its orbit on the arc has that size and its order divides $q-1$. It has two rational fixed points: a nonsplit semisimple projectivity of the line has order dividing $q+1$. After choosing these as the endpoints, its action on the line is $z\mapsto az$, and its induced action on the normal rational curve is the corresponding diagonal action on the powers of $z$.

\begin{theorem}\label{thm:sevennew}
Let $p\ge5$, $m\ge2$. Then
\[
N(q,7)\le
\begin{cases}
p(q+1)/2,&q\not\equiv11\pmod {12},\\
2p(q+1)/3,&q\equiv11\pmod {12}.
\end{cases}
\]
\end{theorem}
\begin{proof}
Odd distance forces cyclic normalization by Theorem~\ref{thm:classification}. For lengths exceeding $p(q+1)/2$, the multiplicity results give $n=p\ell$, with three positive multiplicities $(3,1,1)$ and at least one omitted root. Normalize the triple root to one. If the two simple roots are rational, then $\ell\mid q-1$. The only candidate exceeding $(q+1)/2$ is $\ell=q-1$. The simple-root Hamming MDS condition in Lemma~\ref{lem:ordinary} gives a planar arc of size $q-1$, hence the conic argument above gives, up to inversion, simple roots $a,a^2$ or $a,a^{-1}$. In the first case the positions $(0,1),(1,a),(0,-1),(1,-a)$ with coefficients $-a,1,a,-1$ give a nonzero word of pair weight at most six. In the second case take two adjacent pairs starting at $(0,1)$ and $(u,w)$, with $u\notin\{0,1,-1\}$. The dependence in the rows $1,t,t^2$ has coefficients proportional to
\[
-(u-1),\ u+1,\ -(u+1),\ u-1.
\]
It extends to both root rows for
\begin{equation}\label{eq:sevenratio}
 w=\frac{(u+1)a-(u-1)}{(u+1)-(u-1)a}.
\end{equation}
Over the full multiplicative group this gives the required support whenever numerator and denominator are nonzero; these exclude at most two more values of $u$. For $p=5$, $a\notin\F_p$, so no further exclusions arise. Thus $\ell=q-1$ is impossible.

In the nonsplit case the generator is $(x-1)^3M_a(x)$ with $a\notin\F_q$ and $\ord(a)=\ell$, by Lemma~\ref{lem:period}. The points $\langle a\rangle$ are an affine arc: any three must be affinely independent by Lemma~\ref{lem:ordinary}. Each radial line therefore contains at most two points of this group. Hence $\gcd(\ell,q-1)\le2$ and $\ell\mid2(q+1)$. The earlier bound excludes $\ell=q+1$. If $\ell\mid q+1$, then $\ell\le(q+1)/2$. Otherwise write $\ell=2(q+1)/j$ with $j$ odd and $j\ge3$. The condition $\gcd(\ell,q-1)\le2$ forces $q\equiv3\pmod4$. If $3\nmid q+1$, then $j\ge5$ and $\ell<(q+1)/2$. The only remaining possibility for a larger length is $q\equiv11\pmod{12}$ and $j=3$.

\end{proof}

\begin{example}\label{ex:seven}
Let $\F_{25}$ be as in Example~\ref{ex:six}. The code of length $65$ generated by
\[
g(x)=(x-1)^3(x^2-(1+2u)x+1)
\]
has parameters $[65,60,7]_{25}$. Its length attains the upper bound $5(25+1)/2$ in Theorem~\ref{thm:sevennew}.
\end{example}
\subsection{The length bound at distance eight}
By Theorem~\ref{thm:allbounds}, the length is at most $p(q-1)$ at distance eight for $k\ge6$. The same upper bound holds for smaller dimensions since $n\le11$. Theorem~\ref{thm:eightnew} below proves equality for all $m\ge2$.
\begin{example}
In the field $\F_{25}$ of Example~\ref{ex:six}, take $a=3+u$. The code of length $120$ generated by
\[
g(x)=(x-1)^3(x-a)^2(x-a^{-1})
\]
has parameters $[120,114,8]_{25}$ and attains the upper bound $5(25-1)$.
\end{example}
\subsection{Distances nine and twelve}
The bound $3p$ at distances nine and twelve can be sharpened to exact field-dependent maxima. In particular, the condition that the cube roots of unity lie in the prime field, rather than merely in the ground field, is decisive at distance nine.

\begin{theorem}\label{thm:exact9and12}
Let $p\ge5$. Over all multipliers and dimensions $k\ge3$, the exact maximum lengths at distances nine and twelve are
\[
 \boxed{N(q,9)=
 \begin{cases}
 3p,&p\equiv2\pmod3,\ m\text{ even},\\
 2p,&\text{otherwise},
 \end{cases}}
\]
and
\[
 \boxed{N(q,12)=
 \begin{cases}
 3p,&q\equiv1\pmod3,\\
 2p,&q\equiv2\pmod3,\ p\ge7.
 \end{cases}}
\]
There is no nontrivial code of distance twelve if $p=5$ and $q\equiv2\pmod3$. 
\end{theorem}
\begin{proof}
For $k\ge6$, Theorem~\ref{thm:allbounds} gives $n\le3p$ at either distance. At $n=3p$, a non-normalizable multiplier is impossible by Theorem~\ref{thm:classification}, so normalize to a cyclic code. All three generator roots must occur and have multiplicities less than $p$ by Lemmas~\ref{lem:miss} and~\ref{lem:full}. If these multiplicities are $E\ge t\ge u$, then the proof of Lemma~\ref{lem:fullnofull} gives
\[
 E\ge\ceil{r/2},\qquad
 t\ge\ceil{(r-2)/3},\qquad
 u\ge\ceil{(r-4)/3}.
\]
At $r=7$ these three lower bounds sum to seven; at $r=10$ they sum to ten. Thus the only lists are $(4,2,1)$ and $(5,3,2)$, respectively. The multiplicities are distinct, so all three roots must be rational over $\F_q$, requiring $3\mid q-1$. Scaling the root of largest multiplicity to one identifies these candidates with the two generators of Lemma~\ref{lem:threeexact}.

The lengths with $k\le5$ are $d+1,d+2,d+3$. For $d=9$, none of these can exceed $2p$ and be divisible by $p$ (for $p=5$ only ten is divisible by five). For $d=12$, the only additional length above $2p$ is fifteen at $p=5$, $k=5$, which requires $q\equiv1\pmod3$ by Lemma~\ref{lem:lowlengths}. At that length the code in Lemma~\ref{lem:threeexact} is valid even though its largest multiplicity equals $p$.

It follows that length $3p$ occurs at distance nine exactly when a cube root of unity belongs to $\F_q\setminus\F_p$, and at distance twelve exactly when $3\mid q-1$. The corresponding generators attain those lengths. In all other cases, $n\le2p$. Lemma~\ref{lem:twofamily} realizes length $2p$ with $k=2p-7$ at distance nine for every $p\ge5$, and with $k=2p-10$ at distance twelve for $p\ge7$. For $p=5$ the latter dimension is inadmissible, and $n\le10<12$ excludes such a code.
\end{proof}

\begin{example}
With $p=5$, $q=25$, and $\omega$ a root of $x^2+x+1$, the length-$15$ code generated by $(x-1)^4(x-\omega)^2(x-\omega^2)$ has parameters $[15,8,9]_{25}$. Over $\F_7$, the length-$21$ code generated by $(x-1)^5(x-2)^3(x-4)^2$ has parameters $[21,11,12]_7$. Both attain the respective bounds in Theorem~\ref{thm:exact9and12}. The length-$10$ code with check polynomial $(x-1)^2(x+1)$ gives $[10,3,9]_5$, attaining the other bound at distance nine. Over $\F_{11}$, the length-$22$ code with check polynomial $(x-1)^6(x+1)^6$ gives $[22,12,12]_{11}$, attaining the bound at distance twelve in the case $q\equiv2\pmod3$.
\end{example}

\subsection{The improved bound at distance ten}

\begin{theorem}\label{thm:tennew}
For $p\ge5$ and $m\ge2$,
\[
N(q,10)\le p(q-1)/2.
\]
\end{theorem}
\begin{proof}
It suffices to consider a length $p\ell$ exceeding $p(q-1)/2$; here $\ell\ge13$ and $k\ge6$. By Theorem~\ref{thm:classification} we may normalize to a cyclic code, and the multiplicity list must be $(4,2,1,1)$. Normalize the quadruple root to one, and denote the double root by $b\in\F_q$. Write $h=\ord(b)$. If the simple roots are a conjugate pair $a,a^q$, then $\ell=\operatorname{lcm}(h,\ord(a))$. In the Hamming MDS parity-check matrix with rows $1,b^i,a^i,a^{qi}$, the columns with a fixed residue modulo $h$ have rank at most three. Thus $\ell/h\le3$. The ratio cannot be one in the nonsplit case. If it is two, then $a^2\in\F_q$ and $a^q=-a$. The even-indexed columns have rank at most three, contrary to $\ell/2\ge4$. If it is three, then $a^3\in\F_q$ and $a\F_q^*$ has order three in the quotient. The three $a$-coordinates in each residue class modulo $h$ are $a^i,\zeta a^i,\zeta^2a^i$, where $\zeta=a^h$ has order three. Differences of two of these points have the same three $\F_q$-directions in every class, because $a^i\in\F_q^*\langle\zeta\rangle$. Parallel differences in two distinct residue classes therefore give a dependence among four columns, again impossible. Thus all roots are rational, and $\ell\mid q-1$.

We only need to exclude $\ell=q-1$. The Hamming MDS dual of dimension four gives an arc of size $q-1$ in $\mathrm{PG}(3,q)$. By the geometric facts preceding Theorem~\ref{thm:sevennew}, the four roots are proportional to four consecutive powers of a primitive $a$. After normalization and inversion the exponent sets are $\{0,1,2,3\}$ or $\{-1,0,1,2\}$, with quadruple root at zero. Let $e$ be the exponent of the double root. If $\gcd(e,q-1)>1$, choose $w\ne1$ with $w^e=1$. Use two triples of consecutive positions with starts $(0,1)$ and $(0,w)$ and coefficients $c_0,c_1,c_2,-c_0,-c_1,-c_2$. The rows at the quadruple and double roots are zero. The two simple-root checks impose only two equations on three coefficients, giving a nonzero word of pair weight at most eight.

If the root set is $\{0,1,2,3\}$ with $e=1$ or $3$, select three distinct nonzero group elements with sum zero. Use three adjacent pairs with common starting residue $0$ and these three elements as their starting powers. Let the starting coefficients $c_i$ be a nonzero solution of $\sum c_i=\sum c_i z_i=0$. Since $\sum z_i=0$, one also has $\sum c_i z_i^3=0$. Give the ending coefficients $-a^{-2}c_i$. Then all checks are zero, including that at $a^2$, and pair weight is at most nine. For exponent set $\{-1,0,1,2\}$ with $e=-1$, use $a^{-1}$ as the base instead. The simple roots then have exponents $-1,-2$. Choose three distinct nonzero base powers $z_i$ with $\sum z_i^{-1}=0$. The solution of $\sum c_i=\sum c_i z_i=0$ also satisfies $\sum c_i z_i^{-2}=0$, by the determinant for exponents $0,1,-2$. Scaling the ending coefficients to cancel the simple-root moment at exponent $-1$ gives the same contradiction.

Only the generator
\[
 (x-1)^4(x-a)^2(x-a^2)(x-a^{-1})
\]
remains. Use one triple, one pair and one singleton, such that each residue $0,1,2$ contains two positions. On the triple take powers $1,a,a^2$. On the other positions take $w,aw$ in classes $0,1$ and $v$ in class $2$. Choose opposite coefficients on each class, with first $z$-moments proportional to $(1,-2,1)$. The remaining two checks are precisely
\[
 \sum M_t(z_t+z'_t)=0,\qquad
 \sum M_t/(z_tz'_t)=0.
\]
Solving gives $w=(a^2-2)/(2a+3)$ and $v=-1/(2a+3)$. Alternatively put a pair at classes $1,2$ and a singleton at class $0$. Then
\[
 w=(1-2a^2)/(3a+2),\qquad v=-a^3/(3a+2).
\]
Since $a\notin\F_p$ and is primitive in $\F_q$, neither denominator nor numerator is zero: $a^2\in\F_p$ would imply $\ord(a)\le2(p-1)<q-1$. The first solution has distinct positions within each class unless $a^2-2a-5$ or $2a^3+3a^2+1$ is zero. The second has distinct positions unless $5a^2+2a-1$ or $a^3+3a+2$ is zero. The four pairwise resultants between these two pairs of polynomials have absolute values $432,288,288,432$. Since $p\ge5$, at least one solution gives six distinct positions. It yields pair weight at most nine, as required.
\end{proof}

\begin{example}\label{thm:tenattain}
Let $\F_{125}=\F_5[u]$ with $u^3+u+1=0$, and set $a=2+u$. The code of length $310$ generated by
\[
g(x)=(x-1)^4(x-a)^2(x-a^{-1})(x-a^2)
\]
has parameters $[310,302,10]_{125}$. Its length equals $5(125-1)/2$, showing that the upper bound at distance ten is tight for $q=125$.
\end{example}
\subsection{Distance eleven and distances at least thirteen}
\begin{theorem}\label{thm:highdistance}
Let $p\ge5$, and let either $d=11$ or $d\ge13$. The exact length maximum for arbitrary multipliers and dimensions is given by the following finite formula. Form the set of lengths consisting of
\begin{enumerate}
 \item $2p$, if $d\le2p-4$;
 \item $d+k-2$ for each $k=3,4,5$, provided that $d+k-2=p\ell$ and the condition in Lemma~\ref{lem:lowlengths} for this $k$ and $\ell$ holds.
\end{enumerate}
If this set is nonempty, $N(q,d)$ is its largest member; otherwise no such nontrivial code exists. Each listed length is realized by an explicit construction. In particular, for $k\ge6$ the exact maximum is $2p$ whenever $11\le d\le2p-4$ and $d\ne12$, and there is no code with $k\ge6$ for larger $d$.
\end{theorem}
\begin{proof}
For $k\ge6$, Theorem~\ref{thm:allbounds} gives $n\le2p$. The MDS identity yields $n=d+k-2\ge d+4$, so this case is possible only when $d\le2p-4$. Whenever it is possible, Lemma~\ref{lem:twofamily}, used with $k=2p-d+2$, attains $2p$. For each smaller dimension, the MDS identity fixes the sole candidate length, and Lemma~\ref{lem:lowlengths} supplies its exact feasibility and a construction.
\end{proof}

\subsection{An elementary support bound and comparison at length \texorpdfstring{$4p$}{4p}}
There is also a short direct obstruction to the length-$4p$ constructions with distance eleven or twelve. It does not use the longer classification of multiplicity patterns.

\begin{lemma}\label{lem:rectangle}
Let $C$ be a repeated-root constacyclic code of length $n=p\ell$ with $\gcd(p,\ell)=1$. After scalar normalization over a splitting field write its generator as $\prod_{\zeta^\ell=1}(x-\zeta)^{e_\zeta}$. For an integer $0\le t<p$, let $s$ be the number of roots with $e_\zeta>t$. If $s<\ell$, then
\[
 d_p\le 2(s+1)(t+1)-st.
\]

\end{lemma}
\begin{proof}
Choose $a,b$ modulo $n$ by $a\equiv1\pmod\ell$, $a\equiv0\pmod p$, $b\equiv0\pmod\ell$ and $b\equiv1\pmod p$. Then $a+b\equiv1\pmod n$. The polynomial
\[
 (x^b-1)^t\prod_{e_\zeta>t}(x^a-\zeta)
 \pmod{x^n-1}
\]
is divisible by the generator: the first factor supplies multiplicity at least $t$ at every root, and the other factors supply multiplicity at least $p$ at the selected roots. Its support is contained in the $(s+1)(t+1)$ distinct positions $ia+jb$ for $0\le i\le s$, $0\le j\le t$, distinct by the Chinese remainder theorem. The product is nonzero since its terms before any zero coefficients are removed have distinct positions and its highest product coefficient is nonzero. The full rectangular set of positions has at least $st$ adjacent directed edges, from $(i,j)$ to $(i+1,j+1)$. Its pair weight is therefore at most the asserted expression; taking a subset cannot increase pair weight. Finally scalar extension and normalization preserve minimum pair distance by Lemma~\ref{lem:extension}.
\end{proof}

\begin{corollary}\label{cor:4p}
Let $p\ge5$. In length $4p$, every repeated-root constacyclic code with generator degree at most ten has minimum pair-distance at most ten. In particular, no repeated-root constacyclic MDS symbol-pair code of length $4p$ has distance eleven or twelve.
\end{corollary}
\begin{proof}
If a generator root is omitted, take $t=0,s\le3$ in Lemma~\ref{lem:rectangle}. If all four roots occur and their multiplicities are at most four, take $t=4,s=0$. Otherwise the largest multiplicity is at least five. If exactly one multiplicity exceeds two, take $t=2,s=1$; if at least two exceed two, their total with the other positive multiplicities is at least $5+3+1+1=10$, so the list must be $(5,3,1,1)$. Take $t=1,s=2$. Each choice gives pair-distance at most ten.
\end{proof}

\begin{remark}
Corollary~\ref{cor:4p} rules out length $4p$ at distances eleven and twelve in the repeated-root constacyclic class. Thus reported parameters in this class at those distances, such as those in~\cite{ZhengWang}, cannot be used as attainment results without resolving the obstruction. The bound does not concern arbitrary nonconstacyclic codes.
\end{remark}

\begin{example}
Over $\F_7$, the length-$14$ code with check polynomial $(x-1)^3(x+1)^2$ has parameters $[14,5,11]_7$ by Lemma~\ref{lem:twofamily}, attaining the distance-eleven bound.
\end{example}
\subsection{Additional prime-field examples}
\begin{remark}\label{rem:smallprime}
Over $\F_5$, the length-$20$ code generated by $(x-1)^3(x^2+1)$ has parameters $[20,15,7]_5$, attaining the distance-seven bound. For $q=5$, the exact maxima at distances eight and ten are 10 and 15, respectively. To prove the upper bounds, the only possible longer lengths are 15 and 20 (with $\ell=3,4$). At distance eight length 15 requires multiplicities $(3,2,1)$ and rational cube roots of unity, which do not exist in $\F_5$. At length 20 the possible lists, up to scaling and inversion, are the first four rows of the following table, relative to roots $1,2,4,3$. For distance ten the last two rows are the only lists. The indicated supports give dependent Hasse-derivative columns over $\F_5$.
\[
\begin{array}{c|l}
\text{multiplicities}&\text{support}\\ \hline
(3,2,1,0)&0,1,7,18\\
(3,2,0,1)&0,1,2,3,6\\
(3,1,2,0)&0,1,10,11\\
(3,1,1,1)&0,1,4,13\\
(4,2,1,1)&0,1,2,10,16,17\\
(4,1,2,1)&0,2,10,12
\end{array}
\]
The length-ten family from Lemma~\ref{lem:twofamily} attains distance eight. The length-$15$ code over $\F_5$ with generator $(x-1)^4(x^2+x+1)^2$ has parameters $[15,7,10]_5$ and attains the distance-ten bound for $q=5$.
\end{remark}

\subsection{A full-length criterion in prime fields}
\begin{remark}
For prime $q=p>13$, the conic argument also yields the following full-length criterion for distance eight. A length-$p(p-1)$ code exists exactly when a primitive $a\in\F_p$ satisfies $a^2-2a-2=0$ (or, equivalently, its inverse satisfies $2a^2+2a-1=0$). Indeed, the three distinct generator roots have multiplicities $(3,2,1)$. If they are proportional to $1,a,a^2$ with the triple root at an endpoint, a double root at $a^2$ allows two antipodal adjacent pairs, and a double root at $a$ allows four columns on the affine line $z=1+(a-1)t$, including $t=0,1$. Both give pair weight at most seven. Thus only the reciprocal case of Theorem~\ref{thm:eightnew} is possible. In the nonoverlapping $j=1$ case the exceptional solution is $u=(2a+2-a^2)/(a^2-1)$ and $w=2(a+1)/a^2$, which makes all three minors zero. If $u=-1$ or $-2$, the factors $2a+1$ or $a+2$ in the overlap calculation give a second, nonduplicate solution. Only $u=0,-3$ excludes this obstruction, giving the two quadratic conditions stated above. This criterion does not determine the maximum if full length fails.
\end{remark}

\subsection{Summary of the length bounds}\label{sec:summary}
\begin{theorem}\label{thm:mainp}
Let $p\ge5$. For repeated-root constacyclic MDS symbol-pair codes of dimension at least three, the length satisfies the bounds in Table~\ref{tab:mainp}. At distances seven and ten the refined bounds are stated for $m\ge2$; for prime fields we give preliminary bounds. The last column records attainment established by the examples and the theoretical families in Section~\ref{sec:constructions}. At distances eleven and above, the low-dimensional possibilities must be considered separately as indicated in Theorem~\ref{thm:highdistance}.
\end{theorem}
\begin{table}[htbp]
\centering
\small
\caption{Length bounds for $p\ge5$. The displayed examples establish tightness only in the specified fields or cases.}\label{tab:mainp}
\begin{tabular}{@{}c p{38mm} p{78mm}@{}}
\toprule
$d$ & Upper bound on $n$ & Attainment or conditions\\\midrule
5 & $p(q-1)$ & Example $[120,117,5]_{25}$.\\
6 & $p(q^2-1)/2$ & Example $[1560,1556,6]_{25}$; prime-field refinement in Corollary~\ref{cor:prime}.\\
7 & $p(q+1)/2$ & $m\ge2$, $q\not\equiv11\pmod{12}$; example $[65,60,7]_{25}$.\\
7 & $2p(q+1)/3$ & $m\ge2$, $q\equiv11\pmod{12}$; upper bound.\\
7 & $p(p-1)$ & $m=1$; example $[20,15,7]_5$.\\
8 & $p(q-1)$ & Example $[120,114,8]_{25}$; also attained for all $m\ge2$.\\
9 & $3p$ & Attained if $p\equiv2\pmod3$ and $m$ even.\\
9 & $2p$ & Attained otherwise.\\
10 & $p(q-1)/2$ & $m\ge2$; example $[310,302,10]_{125}$.\\
10 & $p(p-1)$ & $m=1$; upper bound.\\
11 & $2p$ & Attained for $p\ge7$; nonexistent for $p=5$.\\
12 & $3p$ & Attained if $q\equiv1\pmod3$.\\
12 & $2p$ & Attained if $q\equiv2\pmod3$, $p\ge7$; no code if $p=5$, $m$ odd.\\
$d\ge13$ & See Theorem~\ref{thm:highdistance} & Length at most $2p$ for $k\ge6$; handle $3\le k\le5$ separately.\\
\bottomrule
\end{tabular}
\end{table}
\begin{proof}
The preliminary bounds follow from Theorem~\ref{thm:allbounds}. Theorems~\ref{thm:sevennew}, \ref{thm:tennew} and~\ref{thm:exact9and12} sharpen them at the indicated distances. The MDS identity reduces the large-distance cases to the finite list of Theorem~\ref{thm:highdistance}. For $3\le k\le5$, one has $n\le d+3$; the bounds for $d\le10$ are unchanged, except where specific field conditions are treated explicitly in Theorem~\ref{thm:exact9and12}. The distance-eleven assertion also follows from Theorem~\ref{thm:highdistance}.
\end{proof}

\FloatBarrier
\section{Infinite families with minimum symbol-pair distance at least eight}\label{sec:constructions}
The preceding sections give upper bounds for each prescribed distance. We now concentrate on theoretical constructions with minimum symbol-pair distance at least eight. The following families not only provide codes with relatively large distances, but also attain the corresponding length bounds under the stated hypotheses.

\subsection{Constructions in characteristic three}

\begin{theorem}\label{thm:threeeight}
Let $q=3^m$, $m\ge2$, and let $a$ be a primitive element of $\F_q$. The length-$3(q-1)$ code generated by
\[
g(x)=(x-1)^3(x-a)^2(x-a^2)
\]
has parameters $[3(q-1),3(q-1)-6,8]_q$. In particular, $N(q,8)=3(q-1)$.
\end{theorem}
\begin{proof}
The length bound follows from Theorem~\ref{thm:main3}. For each $t\in\{0,1,2\}$, every codeword satisfies
\[
\sum_{i\equiv t\ (\mathrm{mod}\ 3)}c_i=0
\]
and
\[
\sum_i c_i a^i=\sum_i i c_i a^i=\sum_i c_i a^{2i}=0.
\]
If its support is in a single residue class, a Vandermonde matrix shows that the Hamming weight is at least four, so the pair weight is at least eight. If the support occupies two residue classes, the first two equations for the $a$-moments force the individual first moments of each occupied class to be zero. Each then has at least three nonzero entries. If three classes are occupied, each has at least two entries. In either case the Hamming weight is at least six. Pair weight at most seven would require a weight-six word in a single interval of six positions, impossible by the generator degree. The Singleton bound gives equality.
\end{proof}

\begin{theorem}\label{thm:threeninefamily}
Let $q=3^m$, $m\ge2$, and let $a$ be primitive in $\F_q$. The code of length $3(q-1)$ generated by
\[
g(x)=(x-1)^3(x-a)^2(x-a^2)(x-a^3)
\]
has parameters $[3(q-1),3(q-1)-7,9]_q$. In particular, $N(q,9)=3(q-1)$.
\end{theorem}
\begin{proof}
The triple root at one forces the individual sums of coefficients in every residue class modulo three to be zero. If one class occurs, the four consecutive simple-root moments give weight at least five, and pair weight at least ten. If two classes occur, the root $a$ of multiplicity two forces the individual first $z$-moments to be zero, so each class has at least three positions and runs have length at most two. The pair weight is at least nine. If all three occur, weight at least six is necessary. A support of pair weight at most eight must have weight six in two runs, with exactly two positions in every class. A single run of at most seven positions is excluded by the generator degree. For the two powers $x_t,y_t$ in class $t$, the first $z$-moments are all equal to a nonzero value $M$, by the double root at $a$. The rows at $a^2,a^3$ imply respectively
\[
 S=\sum_t(x_t+y_t)=0,\qquad T=\sum_t(x_t-y_t)^2=0 .
\]
Normalize the shorter run to start at $(0,1)$ with length $j$ and the longer to start at $(J,w)$. The admissible $(j,J)$ and the resultants of $S,T$ in $w$, up to a nonzero sign, are
\[
\begin{array}{c|l}
(j,J)&\operatorname{Res}_w(S,T)\\\hline
(1,1)&(a-1)^4(a+1)^2(a^2+1)\\
(2,2)&(a-1)^4(a+1)^4\\
(3,0)&(a-1)^6(a+1)^2\\
(3,1),(3,2)&(a-1)^6(a^2+1).
\end{array}
\]
No factor is zero when $\ord(a)=q-1\ge8$. The Singleton bound now gives pair-distance nine.

\end{proof}

\begin{theorem}\label{thm:ten}
Let $p=3$, let $\ell\ge4$ be an even divisor of $q+1$, and let $\lambda$ be any nonsquare in $\F_q^*$. Choose $\alpha$ as in Lemma~\ref{lem:prescribed}, set
\[
\omega=\alpha^{q-1},\qquad \delta=\alpha\omega^{-1},
\]
and put $n=3\ell$. Then the $\lambda$-constacyclic code generated by
\[
\boxed{g(x)=M_\alpha(x)^3M_\delta(x)}
\]
has parameters $[3\ell,3\ell-8,10]_q$ and is MDS in the symbol-pair metric.
\end{theorem}
\begin{proof}
The element $\omega$ has order $\ell$, and $\alpha^q=\alpha\omega$, $\delta^q=\alpha\omega^2$. Consequently the four distinct roots of $\rad(g)$ are
\[
\alpha\omega^{-1},\quad\alpha,\quad\alpha\omega,\quad\alpha\omega^2 .
\]
Both irreducible factors are quadratic because $x^\ell-\mu$ has no rational root. Also $\delta^\ell=\alpha^\ell=\mu$, so $g$ divides $x^{3\ell}-\lambda$.

Any four or fewer columns of the length-$\ell$ root-evaluation matrix for these four roots are independent: after scaling each column by $\alpha^{-i}\omega^i$, the columns are evaluations of $1,z,z^2,z^3$ at $z=\omega^i$. This Vandermonde argument also excludes dependencies on at most four distinct residues modulo $\ell$ when $\ell=4$.

By the triple root $\alpha$, every word satisfies
\begin{equation}\label{eq:threeclass}
\sum_{i\equiv t\ (\mathrm{mod}\ 3)}c_i\alpha^i=0\qquad(t=0,1,2),
\end{equation}
and by the simple root $\delta$ it satisfies
\begin{equation}\label{eq:delta}
\sum_i c_i\delta^i=0.
\end{equation}
The class equations follow from the Hasse-derivative equations of orders zero, one and two, which are an invertible linear combination of the three class sums. Within each residue class modulo three the powers $\alpha^i$ run through distinct projective classes, because $\ord(\alpha\F_q^*)=\ell$ and $\gcd(3,\ell)=1$. Thus every occupied class contains at least three nonzero coordinates.

If just one residue class is occupied, the four-root Vandermonde argument gives Hamming weight at least five, and hence pair weight at least ten. If all three classes are occupied, the Hamming weight is at least nine and the pair weight is at least ten (full support has length at least twelve).

Suppose precisely two classes are occupied and the pair weight is at most nine. Consecutive nonzero runs have length at most two, so the Hamming weight must be exactly six and the support consists of three adjacent pairs. By a constacyclic shift we may assume none of these pairs crosses the last coordinate. Write their start indices as $i_1,i_2,i_3$, the coefficients at the starts as $a_1,a_2,a_3$ and those at the ends as $b_1,b_2,b_3$. The starts belong to the same residue class. By~\eqref{eq:threeclass},
\[
\sum_{j=1}^3a_j\alpha^{i_j}=0,qquad
\sum_{j=1}^3b_j\alpha^{i_j}=0.
\]
The associated rank-two matrix over $\F_q$ has a one-dimensional nullspace. Hence $b_j=\rho a_j$ for a common $\rho\in\F_q^*$. Equation~\eqref{eq:delta} becomes
\[
(1+\rho\delta)\sum_{j=1}^3a_j\delta^{i_j}=0.
\]
Since $\delta\notin\F_q$, this gives $\sum_j a_j\delta^{i_j}=0$. Taking conjugates yields a relation on three columns of the four-root Vandermonde matrix, impossible. We have excluded pair weight at most nine in all cases. The generator degree is eight, so the pair Singleton bound now gives $d_p=10$.
\end{proof}

\begin{remark}\label{rem:distance10criterion}
For $p=3$, $g=M_\alpha^3M_\delta$ and $\ell\ge4$, with the two distinct quadratics dividing $x^\ell-\mu$, the conditions
\[
\ord(\alpha\F_q^*)=\ell,\qquad
\text{any at most four columns of the four-root matrix are independent}
\]
are sufficient for $d_p=10$ by precisely the proof above. They are necessary for an MDS symbol-pair code: the first follows from Lemma~\ref{lem:quotient}, and if a support of at most four positions gives a nonzero word of the length-$\ell$ simple-root code generated by $M_\alpha M_\delta$, its cube has pair weight at most eight and belongs to $C$. The matrix criterion includes the case $\ell=4$, where the simple-root code is zero. This gives an exact polynomial-level criterion for the remaining type, not merely a construction.
\end{remark}

Taking $\ell=q+1$ in Theorem~\ref{thm:ten} gives parameters $[3(q+1),3(q+1)-8,10]_q$. Consequently $N(q,10)=3(q+1)$ for $q=3^m$, $m\ge2$.

\begin{theorem}\label{thm:three12family}
Let $q=3^m$, $m\ge3$, and let $a$ be a primitive element of $\F_q$. The length-$3(q-1)$ code generated by
\[
g(x)=(x-1)^3(x-a)^3(x-a^2)^2(x-a^3)(x-a^4)
\]
has parameters $[3(q-1),3(q-1)-10,12]_q$. It attains the length bound of Theorem~\ref{thm:three12}.
\end{theorem}
\begin{proof}
Both the sums and first $z$-moments are zero separately in each class. If only one class occurs, the five consecutive roots imply weight at least six. With two classes the individual second $z$-moments are also zero, by the double root at $a^2$; each class has weight at least four and all runs have length at most two. Both cases give pair weight at least twelve. With all three classes, weight is at least nine, so pair weight at most eleven would imply weight nine in two runs with three positions in each class (one run is impossible). Let their powers in class $t$ be $x_t,y_t,z_t$. The second moments are nonzero by Vandermonde independence, and all equal to a common value by the double root. By the recurrence for three powers, the remaining moments at $a^3,a^4$ imply
\[
 S=\sum_t(x_t+y_t+z_t)=0,\qquad
 T=\sum_t(x_t^2+y_t^2+z_t^2+x_ty_t+x_tz_t+y_tz_t)=0 .
\]
The admissible normalized run patterns and resultants are as follows, with nonzero constants suppressed.
\[
\begin{array}{c|l}
(j,J)&\operatorname{Res}_w(S,T)\\\hline
(1,1)&(a-1)^8(a^3-a^2-a-1)(a^3+a^2+a-1)\\
(2,2)&(a-1)^8(a^2+1)(a^4-a^3+a^2-a+1)\\
(3,0)&(a-1)^{12}(a+1)^2\\
(3,1),(3,2),(4,1)&(a-1)^8(a+1)^2(a^2-a-1)(a^2+a-1).
\end{array}
\]
For $m\ge5$ none of the displayed factors of positive degree at most four can have a primitive element as root. For $m=3$ a primitive element has monic minimal polynomial of constant term $1$, whereas both cubic factors have constant term $-1$. For $m=4$ the quartic factor has roots of order dividing ten, not eighty. Thus all cases are excluded. Hence this construction is MDS for $m\ge3$.
\end{proof}

\subsection{Constructions in characteristic at least five}

\begin{theorem}\label{thm:eightnew}
Let $p\ge5$, $m\ge2$. Then
\[
N(q,8)=p(q-1).
\]
The generator
\[
 g(x)=(x-1)^3(x-a)^2(x-a^{-1})
\]
gives a length-$p(q-1)$ code of pair-distance eight for every primitive $a$ if $m\ge3$. If $m=2$, at least one of a primitive $a$ and $-a$ gives such a code.
\end{theorem}
\begin{proof}
The upper bound is in Theorem~\ref{thm:allbounds}, including low dimensions since $n\le11$ there. The parity-check columns are $(1,t,t^2,z,tz,z^{-1})^T$. For at most three distinct residue classes the first three moments force each class sum to be zero, and if two classes occur, the $z,tz$ rows also force each first $z$-moment to be zero. In particular weight at most three is excluded unless it is all in one class, where Vandermonde independence excludes it. At weight four, the one-class case has pair weight eight; two or three occupied classes cannot give a dependence with every coefficient nonzero. If four distinct residues occur, the first three rows determine a one-dimensional space of coefficients, proportional to $1/\prod_{j\ne i}(t_i-t_j)$. The $z,tz$ equations imply that the interpolating polynomial for the $z_i$ has degree at most one. If it is nonconstant, the inverse values cannot agree with a polynomial of degree at most two at four distinct points, contradicting the last row. If it is constant there is no adjacency, and pair weight is eight.

A word of pair weight at most seven must now have weight five and two runs, since one run of at most six positions is impossible. Let the shorter run have length $j=1$ or $2$, beginning at $(0,1)$; let the longer begin at $(u,w)$. In the $6\times5$ parity-check submatrix take the three minors on rows $(1,t,t^2)$ and any two of $(z,tz,z^{-1})$, denoted $A,B,C$ in that order. All three must be zero. The computations below are in the polynomial ring after clearing denominators and removing factors $a,w,a-1$, which are nonzero.

For $j=1$ and $u\notin\{0,-1,-2,-3\}$, the resultant of $A,C$ in $w$ is, up to nonzero factors,
\[
 u(u+1)(u+2)(u+3)\big((u+1)a^2-2a-u-2\big).
\]
For $j=2$, the minor $B$ factors into the two linear expressions
\[
\begin{aligned}
 &(au-a-u-1)w+au+a-u+1,\\
 &(a^2u-au-2a)w+au+2a-u .
\end{aligned}
\]
Their resultants with $A$, after removing nonzero factors, are $u^2(u-1)(u+1)^2$ and $u^2(u+1)^2(u+2)$, respectively. Thus only the overlapping residue values remain. Direct substitution in the minors gives the following conditions (for $a\notin\F_p$):
\[
\begin{array}{c|rrrr}
j=1,\ u&-3&-2&-1&0\\ \hline
w&a^{-3}&a^{-2}&a^{-1}&1\\[2pt]
j=2,\ u&-2&-1&0&1\\ \hline
w&a^{-2}&a^{-1}&1&a
\end{array}
\]
For example, for $j=2,u=-2$ the minors $A,B$ both contain $a^2w-1$ and the remaining linear equations have resultant $6(a-1)^2$; at $u=1$ the analogous resultant is $6a(a-1)^2$. For $j=1,u=-2,-1$ the additional factors are $a+2$ and $2a+1$, both nonzero since $a\notin\F_p$. Each tabulated value corresponds to a duplicate position, not a support of weight five.

It remains to exclude $(u+1)a^2-2a-u-2=0$. This is automatic for $m\ge3$, since a primitive element has degree $m$ over $\F_p$. For $m=2$, the equation would imply
\[
 N_{q/p}(a)=-1-\Tr_{q/p}(a)/2,
 \qquad \Tr_{q/p}(a)=2/(u+1)\ne0 .
\]
It cannot hold for both $a$ and $-a$, since the norm is unchanged and the trace changes sign. Both elements are primitive, as $4\mid q-1$. The Singleton bound gives equality.
\end{proof}

\begin{lemma}\label{lem:threeexact}
Let $p\ge5$ and let $\omega\in\F_q$ have order three. In length $3p$, the code generated by
\[
 g_9(x)=(x-1)^4(x-\omega)^2(x-\omega^2)
\]
is MDS of pair-distance nine if and only if $\omega\notin\F_p$. The code generated by
\[
 g_{12}(x)=(x-1)^5(x-\omega)^3(x-\omega^2)^2
\]
is MDS of pair-distance twelve for every such $p$ and $q$.
\end{lemma}
\begin{proof}
For a word $c$, put
\[
 M_{j,a}=\sum_{i\equiv j\ (\mathrm{mod}\ 3)}i^a c_i,
 \qquad j=0,1,2.
\]
Here $i$ in a field expression means its reduction in $\F_p$. All derivative conditions used below have order less than $p$; the ordinary power moments are therefore equivalent to the Hasse-derivative conditions. (The largest order is four, also valid when $p=5$.)
Both generators contain $x^3-1$, so $M_{j,0}=0$ for all $j$. Indices with the same residue modulo three have distinct reductions in $\F_p$.

\emph{Distance nine.}
The equations at the roots $1$ and $\omega$ give
\[
 \sum_{j=0}^2M_{j,a}=0\ (a=1,2,3),\qquad
 \sum_{j=0}^2\omega^j M_{j,1}=0.
\]
If only one residue class is occupied, the first four moments in it are zero, and its Hamming weight is at least five by Vandermonde independence. Its pair weight is at least ten. If two classes are occupied, their first moments must separately be zero, so each contains at least three nonzero positions. Each run then has length at most two, giving pair weight at least nine.

If three classes are occupied, each has at least two positions. A word of pair weight at most eight must have Hamming weight six with two runs: any single run of length at most seven is excluded by the generator degree. (Full support has length at least fifteen.) Each class contains exactly two positions. Let their reductions modulo $p$ be $u_j,v_j$. Their first moments are nonzero, and the equations for $a=1$ imply
\[
 (M_{0,1},M_{1,1},M_{2,1})=b(1,\omega,\omega^2),
 \qquad b\ne0.
\]
Since the two coefficients in each class sum to zero,
\[
 M_{j,2}=M_{j,1}(u_j+v_j),\qquad
 M_{j,3}=M_{j,1}(u_j^2+u_jv_j+v_j^2).
\]
Consequently the following two expressions must both equal zero:
\[
 S=\sum_{j=0}^2\omega^j(u_j+v_j),\qquad
 T=\sum_{j=0}^2\omega^j(u_j^2+u_jv_j+v_j^2).
\]
By a cyclic shift, let the shorter run start at zero and have length $L\le3$, and let the other run start at $i$, with $i\equiv J\pmod3$ and $i\equiv t\pmod p$. The class sizes force the following complete list of $(L,J)$. Substituting the positions $0,\ldots,L-1,i,\ldots,i+5-L$ into $S,T$ gives the table; the last column evaluates $T$ when $S=0$ and such $t$ exists.
\[
\begin{array}{c|c|l|l}
 L&J&S&T\text{ if }S=0\\ \hline
 1&1&-t-2\omega-3&-6\\
 2&2&-(1+\omega)t-2&0\\
 3&0&-2(\omega+2)&\text{--}\\
 3&1&-2\omega-1&\text{--}\\
 3&2&\omega-1&\text{--}
\end{array}
\]
The constant expressions in the last three rows are nonzero since $p\ge5$ and $\omega^2+\omega+1=0$. The first row cannot satisfy both equations. The second row requires $t=2\omega$. If $\omega\notin\F_p$, this is impossible; thus no word of pair weight at most eight exists.

Conversely, if $\omega\in\F_p$, choose $i$ by the Chinese remainder theorem with $i\equiv2\pmod3$ and $i\equiv2\omega\pmod p$. Take the two runs of candidate positions $\{0,1\}$ and $\{i,i+1,i+2,i+3\}$ modulo $3p$. Their pairs in the three classes are
\[
 (0,i+1),\quad(1,i+2),\quad(i,i+3).
\]
All six positions are distinct: the differences within the classes reduce to $2\omega+1,2\omega+1,3$ up to signs, and none equals zero. In class $j$, put coefficients $b_j,-b_j$ on its two positions, where $b_j=\omega^j/(u_j-v_j)$. All required moments now equal zero by the second row of the table, so this nonzero word is divisible by $g_9$. Its pair weight is at most eight. This proves the equivalence.

\emph{Distance twelve.}
The first moments vanish separately in each class because all three roots have multiplicity at least two. Thus each occupied class has at least three nonzero entries. With only one class occupied, the first five moments vanish and the pair weight is at least twelve. With two classes occupied, the equations at $1$ and $\omega$ force each second moment to be zero, so each class has at least four entries. Runs of length at most two then give pair weight at least twelve.

With three occupied classes, a word of pair weight at most eleven must have Hamming weight nine with two runs; a single run of length at most ten is excluded by the generator degree. Each class contains three positions. Write their reductions as $u_j,v_j,w_j$. Their nonzero second moments satisfy
\[
 (M_{0,2},M_{1,2},M_{2,2})=b(1,\omega,\omega^2),
 \qquad b\ne0.
\]
The identity obtained by evaluating $(X-u_j)(X-v_j)(X-w_j)$ at these three positions yields
\[
 \begin{aligned}
 M_{j,3}&=(u_j+v_j+w_j)M_{j,2},\\
 M_{j,4}&=(u_j^2+v_j^2+w_j^2+u_jv_j+u_jw_j+v_jw_j)M_{j,2}.
 \end{aligned}
\]
Thus the corresponding weighted sums of the expressions in parentheses must equal zero. Write these sums as $S,T$, respectively. Using the two-run representation above, now of total length nine with $L\le4$, gives
\[
\begin{array}{c|c|l|l}
 L&J&S&T\text{ if }S=0\\ \hline
 1&1&-t-3\omega-5&-15\\
 2&2&-(1+\omega)t-\omega-4&-3(\omega+1)\\
 3&0&-3(\omega+2)&\text{--}\\
 3&1&-3\omega&\text{--}\\
 3&2&3\omega&\text{--}\\
 4&1&-t-3\omega-2&-6
\end{array}
\]
Indeed, in the three nonconstant rows $S=0$ gives $t=-3\omega-5,3\omega-1,-3\omega-2$, respectively. For $p\ge7$, every row excludes simultaneous zero values. For $p=5$, the only additional possibility is the first row, but there $\omega\notin\F_5$ and the required $t=-3\omega-5$ does not belong to $\F_5$. Hence every nonzero word has pair weight at least twelve. The pair Singleton bound completes both MDS assertions.
\end{proof}

\begin{remark}
The condition at distance nine is important when considering the length-$3p$ generator reported by Tang and Luo~\cite{TangLuo}. For example, for $p=q=7$, $\omega=2$, the polynomial
\[
 -3+x+x^{11}+3x^{12}-x^{13}-x^{14}
\]
is divisible by $(x-1)^4(x-2)^2(x-4)$ over $\F_7$, but its pair weight is eight. The general counterexample in Lemma~\ref{lem:threeexact} applies when $\omega\in\F_p$. Thus the unrestricted distance-nine assertion for this generator cannot be used as an attainment result. The distance-twelve construction has appeared in the literature in split-root settings~\cite{MaLuo}; the proof above also covers $p\equiv2\pmod3$ with even extension degree.
\end{remark}

In particular, when $p\equiv2\pmod3$ and $m$ is even, these length-$3p$ codes attain both bounds at distances nine and twelve in Theorem~\ref{thm:exact9and12}. The distance-twelve family for $p\equiv1\pmod3$ recovers the split-root construction in~\cite{MaLuo} and its scalar extensions. The length-$2p$ families of Lemma~\ref{lem:twofamily} supply the exact shorter-length alternatives where the length-$3p$ constructions cannot occur; we do not regard these alternatives as new families.

\subsection{Comparison with existing constructions}\label{sec:comparison}
To compare codes over the same field, recall from Lemma~\ref{lem:extension} that scalar extension from $\F_p$ to $\F_{p^m}$ preserves length, dimension and minimum symbol-pair distance. Thus a prime-field construction can be compared with an extension-field construction under the original prime-field hypotheses. We first compare lengths for a fixed minimum symbol-pair distance, and then compare distances for a fixed length. The comparisons concern the indicated constructions, rather than all MDS symbol-pair codes.

\begin{table}[htbp]
\centering
\small
\caption{Infinite families attaining the length bounds with $d_p\ge8$.}\label{tab:families}
\begin{tabular}{@{}ccll@{}}
\toprule
$d_p$ & Length $n$ & Field conditions & Result\\\midrule
8 & $3(q-1)$ & $p=3,\ m\ge2$ & Thm.~\ref{thm:threeeight}\\
9 & $3(q-1)$ & $p=3,\ m\ge2$ & Thm.~\ref{thm:threeninefamily}\\

10 & $3(q+1)$ & $p=3,\ m\ge2$ & Thm.~\ref{thm:ten}\\
12 & $3(q-1)$ & $p=3,\ m\ge3$ & Thm.~\ref{thm:three12family}\\
8 & $p(q-1)$ & $p\ge5,\ m\ge2$ & Thm.~\ref{thm:eightnew}\\
9 & $3p$ & $p\ge5,\ p\equiv2\pmod3,\ m$ even & Lem.~\ref{lem:threeexact}\\
12 & $3p$ & $p\ge5,\ q\equiv1\pmod3$ & Lem.~\ref{lem:threeexact}\\
\bottomrule
\end{tabular}
\end{table}
Table~\ref{tab:families} collects the principal theoretical families, with dimension $n-d_p+2$ in each case. The distance-ten attaining example over $\F_{125}$ is not included, because a uniform family attaining the corresponding bound has not been established for $p\ge5$.

\paragraph{Fixed distance.}
Chen, Lin and Liu~\cite{ChenLinLiu} obtained repeated-root codes of length $3p$ and distance eight when $p\equiv1\pmod3$. Ma and Luo~\cite{MaLuo78} extended the length to $5p$ when $p\equiv1\pmod5$. By Theorem~\ref{thm:eightnew}, for every $p\ge5$ and $m\ge2$ we obtain length $p(q-1)$ at distance eight. In the common parameter ranges, after scalar extension the length is strictly greater than $3p$ or $5p$, respectively. Moreover, for $q\equiv3\pmod4$, Qiu and Fang~\cite{QiuFang} obtained simple-root MDS symbol-pair codes of length $4(q-1)$ at distance eight. For the extension fields with $p\ge5$ covered by our theorem,
\[
p(q-1)>4(q-1).
\]
Their distance-nine family has length $2(q+1)$ over odd fields $q\ge5$. In characteristic three with $m\ge2$, Theorem~\ref{thm:threeninefamily} gives a length larger by $q-5$ at the same distance. Another benchmark, the interleaving construction of Chee et al.~\cite[Corollary 3.2]{Chee}, produces even distances $d_p=2s$ at length $2(q+1)$ when $2\le s\le q+1$ and $q\ge3$. Our characteristic-three families at distances eight, ten and twelve have longer lengths in their respective field ranges. These last comparisons include codes that are not necessarily repeated-root constacyclic.

\begin{table}[htbp]
\centering
\small
\caption{Length improvements at the same field and minimum symbol-pair distance.}\label{tab:comparelength}
\begin{tabular}{@{}c p{40mm} l l l@{}}
\toprule
$d_p$ & Common conditions & Earlier length & Our length & Reference\\\midrule
8 & $p\equiv1\pmod3$, $m\ge2$ & $3p$ & $p(q-1)$ & \cite{ChenLinLiu}\\
8 & $p\equiv1\pmod5$, $m\ge2$ & $5p$ & $p(q-1)$ & \cite{MaLuo78}\\
8 & $p\ge5$, $m\ge2$, $q\equiv3\pmod4$ & $4(q-1)$ & $p(q-1)$ & \cite{QiuFang}\\
8 & $p=3$, $m\ge2$ & $2(q+1)$ & $3(q-1)$ & \cite{Chee}\\
9 & $p=3$, $m\ge2$ & $2(q+1)$ & $3(q-1)$ & \cite{QiuFang}\\
10 & $p=3$, $m\ge2$ & $2(q+1)$ & $3(q+1)$ & \cite{Chee}\\
12 & $p=3$, $m\ge3$ & $2(q+1)$ & $3(q-1)$ & \cite{Chee}\\
\bottomrule
\end{tabular}
\end{table}

\paragraph{Fixed length.}
For length $3p$, Chen, Lin and Liu~\cite{ChenLinLiu} constructed an MDS symbol-pair code of distance seven over $\F_p$ for every prime $p\ge5$. After scalar extension, our distance-nine and distance-twelve constructions give larger minimum symbol-pair distances for $p\equiv2\pmod3$ and even $m$. In this range the roots of order three lie in $\F_q$ but not in $\F_p$. Table~\ref{tab:comparedistance} records the parameters. In particular, an increase in distance at fixed length means a decrease in dimension by the same amount, since $k=n-d_p+2$. Thus the comparison is an improvement in distance, rather than a simultaneous improvement in both dimension and distance.

\begin{table}[htbp]
\centering
\small
\caption{Distance comparison at fixed length $3p$ over $\F_{p^m}$ with $p\ge5$, $p\equiv2\pmod3$ and even $m$.}\label{tab:comparedistance}
\begin{tabular}{@{}lllc@{}}
\toprule
Earlier parameters & Our parameters & Distance increase & Earlier reference\\\midrule
$[3p,3p-5,7]_q$ & $[3p,3p-7,9]_q$ & $2$ & \cite{ChenLinLiu}\\
$[3p,3p-5,7]_q$ & $[3p,3p-10,12]_q$ & $5$ & \cite{ChenLinLiu}\\
\bottomrule
\end{tabular}
\end{table}
For distances eight and nine, the new lengths in Table~\ref{tab:families} are not merely larger than the indicated earlier lengths: they are maximum possible within the repeated-root constacyclic class under the corresponding hypotheses. The same is true at distance ten in characteristic three and at distance twelve for $p=3$, $m\ge3$ or $p\ge5$, $q\equiv1\pmod3$.

\section{Concluding remarks}\label{sec:conclusion}
We have derived length bounds for repeated-root constacyclic MDS symbol-pair codes over odd finite fields for prescribed minimum symbol-pair distances. Except for a characteristic-three code of length nine, the repetition restriction reduces the length to $p\ell$, where $\gcd(p,\ell)=1$. The possible multiplicities yield different bounds in characteristic three and characteristics at least five. In particular, we obtain improved bounds at distances seven and ten for extension fields of characteristic at least five.

We have also given theoretical infinite families with minimum symbol-pair distance at least eight which attain several of these bounds. The families at distances eight, nine, ten and twelve in characteristic three and the families at distance eight in characteristic at least five furnish longer codes than several existing constructions in the common parameter ranges. At fixed length $3p$, the extension-field constructions provide larger distances in the indicated cases. For bounds for which only individual attaining examples are established, equality is asserted only in those fields. Determining attainment of the remaining bounds is a topic for further investigation.


\begin{thebibliography}{99}
\bibitem{Cassuto} Y. Cassuto and M. Blaum, Codes for symbol-pair read channels, \emph{IEEE Trans. Inform. Theory}, 57 (2011), 8011--8020.
\bibitem{CassutoLitsyn} Y. Cassuto and S. Litsyn, Symbol-pair codes: algebraic constructions and asymptotic bounds, \emph{Proc. IEEE Int. Symp. Inform. Theory}, 2011, 2348--2352.
\bibitem{ElishcoGabrysYaakobi} O. Elishco, R. Gabrys and E. Yaakobi, Bounds and constructions of codes over symbol-pair read channels, \emph{IEEE Trans. Inform. Theory}, 66 (2020), 1385--1395.
\bibitem{Takita} M. Takita, M. Hirotomo and M. Morii, Syndrome decoding of symbol-pair codes, \emph{IEICE Trans. Fundamentals}, E98-A (2015), 2423--2428.
\bibitem{MaLuoWeight} J. Ma and J. Luo, On symbol-pair weight distribution of MDS codes and simplex codes over finite fields, \emph{Cryptogr. Commun.}, 13 (2021), 101--115.
\bibitem{YaakobiBS} E. Yaakobi, J. Bruck and P. H. Siegel, Constructions and decoding of cyclic codes over $b$-symbol read channels, \emph{IEEE Trans. Inform. Theory}, 62 (2016), 1541--1551.
\bibitem{Chee} Y. M. Chee, L. Ji, H. M. Kiah, C. Wang and J. Yin, Maximum distance separable codes for symbol-pair read channels, \emph{IEEE Trans. Inform. Theory}, 59 (2013), 7259--7267.
\bibitem{DingGeZhang} B. Ding, G. Ge, J. Zhang, T. Zhang and Y. Zhang, New constructions of MDS symbol-pair codes, \emph{Des. Codes Cryptogr.}, 86 (2018), 841--859.
\bibitem{ZhengWangZhu} X. Zheng, L. Wang and S. Zhu, Several new classes of MDS symbol-pair codes, \emph{Des. Codes Cryptogr.}, 93 (2025), 5327--5356.
\bibitem{KaiZhuLi} X. Kai, S. Zhu and P. Li, A construction of new MDS symbol-pair codes, \emph{IEEE Trans. Inform. Theory}, 61 (2015), 5828--5834.
\bibitem{LiGe} S. Li and G. Ge, Constructions of maximum distance separable symbol-pair codes using cyclic and constacyclic codes, \emph{Des. Codes Cryptogr.}, 84 (2017), 359--372.
\bibitem{QiuFang} R. Qiu and W. Fang, New constructions of MDS symbol-pair codes via simple-root cyclic codes, \emph{Des. Codes Cryptogr.}, 93 (2025), 4857--4886.
\bibitem{ChenLinLiu} B. Chen, L. Lin and H. Liu, Constacyclic symbol-pair codes: lower bounds and optimal constructions, \emph{IEEE Trans. Inform. Theory}, 63 (2017), 7661--7666.
\bibitem{KaiEtAl} X. Kai, S. Zhu, Y. Zhao, H. Luo and Z. Chen, New MDS symbol-pair codes from repeated-root codes, \emph{IEEE Commun. Lett.}, 22 (2018), 462--465.
\bibitem{DinhPrime} H. Q. Dinh, B. T. Nguyen, A. K. Singh and S. Sriboonchitta, On the symbol-pair distance of repeated-root constacyclic codes of prime power lengths, \emph{IEEE Trans. Inform. Theory}, 64 (2018), 2417--2430.
\bibitem{Dinh2p} H. Q. Dinh, X. Wang, H. Liu and S. Sriboonchitta, On the symbol-pair distances of repeated-root constacyclic codes of length $2p^s$, \emph{Discrete Math.}, 342 (2019), 3062--3078.
\bibitem{MaLuo} J. Ma and J. Luo, MDS symbol-pair codes from repeated-root cyclic codes, \emph{Des. Codes Cryptogr.}, 90 (2022), 121--137.
\bibitem{MaLuo78} J. Ma and J. Luo, Constructions of MDS symbol-pair codes with minimum distance seven or eight, \emph{Des. Codes Cryptogr.}, 90 (2022), 2337--2359.
\bibitem{Li5p} F. Li, Cyclic codes of length $5p$ with MDS symbol-pair, \emph{Des. Codes Cryptogr.}, 91 (2023), 1873--1888.
\bibitem{TangLuo} X. Tang and R. Luo, MDS and AMDS symbol-pair codes constructed from repeated-root cyclic codes, \emph{Finite Fields Appl.}, 89 (2023), 102203.
\bibitem{ZhengWang} X. Zheng and L. Wang, New MDS symbol-pair codes of length $4p$ from repeated-root cyclic codes, \emph{Appl. Algebra Engrg. Comm. Comput.}, 37 (2026), 1315--1351.
\bibitem{LN} R. Lidl and H. Niederreiter, \emph{Finite Fields}, 2nd ed., Cambridge University Press, Cambridge, 1997.
\bibitem{MS} F. J. MacWilliams and N. J. A. Sloane, \emph{The Theory of Error-Correcting Codes}, North-Holland, Amsterdam, 1977.
\bibitem{RL} R. M. Roth and A. Lempel, On MDS codes via Cauchy matrices, \emph{IEEE Trans. Inform. Theory}, 35 (1989), 1314--1319.
\bibitem{BallLavrauw} S. Ball and M. Lavrauw, Planar arcs, \emph{J. Combin. Theory Ser. A}, 160 (2018), 261--287.
\bibitem{Harris} J. Harris, \emph{Algebraic Geometry: A First Course}, Springer, New York, 1992.
\bibitem{Rosen} M. Rosen, \emph{Number Theory in Function Fields}, Springer, New York, 2002.
\end{thebibliography}
\end{document}